\documentclass{lightspec_techreport}

\usepackage{amsmath,amsfonts,bm}

\def\eqref#1{equation~\ref{#1}}

\def\1{\bm{1}}

\DeclareMathAlphabet{\mathsfit}{\encodingdefault}{\sfdefault}{m}{sl}
\SetMathAlphabet{\mathsfit}{bold}{\encodingdefault}{\sfdefault}{bx}{n}

\usepackage{xcolor}
\usepackage{xspace}
\usepackage{booktabs}
\usepackage{balance}
\usepackage{array}
\usepackage{mathrsfs}
\usepackage{amsmath,amsfonts,amsthm}
\usepackage{enumitem} 
\usepackage{graphicx}
\usepackage{extarrows}
\usepackage{subcaption}
\usepackage{verbatim}
\usepackage{makecell}
\usepackage{diagbox}
\usepackage{bm}
\usepackage{multirow}
\usepackage{float}
\usepackage{placeins}
\usepackage{xspace}
\usepackage[linesnumbered, ruled]{algorithm2e}
\usepackage{epstopdf}
\usepackage{setspace}
\usepackage[super]{nth}
\usepackage{fancyhdr}
\usepackage{lipsum,multicol}
\usepackage{url}
\usepackage{xcolor}
\usepackage{colortbl}
\usepackage{booktabs}
\usepackage{diagbox}
\usepackage{caption}
\usepackage{ragged2e}
\usepackage{wrapfig}
\usepackage{tikz}
\usepackage{hyperref}
\usepackage{graphicx}
\usepackage[normalem]{ulem}
\usepackage{tabularx}

\usepackage{microtype}
\usepackage{graphicx}
\usepackage{subcaption}
\usepackage{booktabs} %

\usepackage{hyperref}

\usepackage[capitalize,noabbrev]{cleveref}

\usepackage[textsize=tiny]{todonotes}

\usepackage{xcolor}

\definecolor{Rosewater}{HTML}{dc8a78}
\definecolor{Flamingo}{HTML}{dd7878}
\definecolor{Pink}{HTML}{ea76cb}
\definecolor{Mauve}{HTML}{8839ef}
\definecolor{Red}{HTML}{d20f39}
\definecolor{Maroon}{HTML}{e64553}
\definecolor{Peach}{HTML}{fe640b}
\definecolor{Yellow}{HTML}{df8e1d}
\definecolor{Green}{HTML}{40a02b}
\definecolor{Teal}{HTML}{179299}
\definecolor{Sky}{HTML}{04a5e5}
\definecolor{Sapphire}{HTML}{209fb5}
\definecolor{Blue}{HTML}{1e66f5}
\definecolor{Lavender}{HTML}{7287fd}
\definecolor{CText}{HTML}{4c4f69}     %
\definecolor{Subtext1}{HTML}{5c5f77}
\definecolor{Subtext0}{HTML}{6c6f85}
\definecolor{Overlay2}{HTML}{7c7f93}
\definecolor{Overlay1}{HTML}{8c8fa1}
\definecolor{Overlay0}{HTML}{9ca0b0}
\definecolor{Surface2}{HTML}{acb0be}
\definecolor{Surface1}{HTML}{bcc0cc}
\definecolor{Surface0}{HTML}{ccd0da}
\definecolor{Base}{HTML}{eff1f5}      %
\definecolor{Mantle}{HTML}{e6e9ef}    %
\definecolor{Crust}{HTML}{dce0e8}     %

\theoremstyle{plain}

\theoremstyle{definition}

\theoremstyle{remark}

\def\BibTeX{{\rm B\kern-.05em{\sc i\kern-.025em b}\kern-.08em
    T\kern-.1667em\lower.7ex\hbox{E}\kern-.125emX}}

\providecommand{\method}{LightSpec\xspace}
\allowdisplaybreaks[4]

\newcommand{\mypara}[1]{\vspace{0.05cm}\noindent{\bf {#1}.}~}

\usepackage{newtxmath}

\newcommand{\LightSpecTechnicalReport}{}
\reportshowlogotrue

\hypersetup{
  pdftitle={LightSpec: Resilient Speculative Decoding for Scalable LLM Serving via Dynamic Scheduling},
  pdfauthor={Junyi Chen, Shihao Bai, Zaijun Wang, Xintong Zhao, Chenzhi Hu, Huiyang Xu, Zhou Ting, Hengsheng Lun, Ruihao Gong, Shengzhong Liu, Fan Wu, Guihai Chen},
  pdfsubject={Technical Report}
}

\makeatletter
\renewenvironment{figure*}{\@float{figure}}{\end@float}
\renewenvironment{table*}{\@float{table}}{\end@float}
\makeatother
\AtBeginEnvironment{figure}{\centering}
\title{\method: Resilient Speculative Decoding for Scalable LLM Serving via Dynamic Scheduling\\[4pt]
  {\large Technical Report}}
\newcommand{\reportauthor}[3]{%
  \mbox{\href{https://openreview.net/profile?id=~#1}{\textcolor{black}{#2}}%
    \textsuperscript{#3}}}

\author{%
  \reportauthor{Junyi_Chen7}{Junyi Chen}{1}\quad
  \reportauthor{Shihao_Bai1}{Shihao Bai}{2}\quad
  \reportauthor{Zaijun_Wang1}{Zaijun Wang}{2}\quad
  \reportauthor{Xintong_Zhao1}{Xintong Zhao}{4}\\[3pt]
  \reportauthor{Chenzhi_Hu1}{Chenzhi Hu}{1}\quad
  \reportauthor{Huiyang_Xu2}{Huiyang Xu}{3}\quad
  \reportauthor{Zhou_Ting1}{Zhou Ting}{3}\quad
  \reportauthor{Hengsheng_Lun1}{Hengsheng Lun}{3}\\[3pt]
  \reportauthor{Ruihao_Gong1}{Ruihao Gong}{2}\quad
  \reportauthor{Shengzhong_Liu1}{Shengzhong Liu}{1}\quad
  \reportauthor{Fan_Wu10}{Fan Wu}{1}\quad
  \reportauthor{Guihai_Chen3}{Guihai Chen}{1}\\[9pt]
  {\small \textsuperscript{1}Shanghai Jiao Tong University\qquad
    \textsuperscript{2}SenseTime Research}\\[2pt]
  {\small \textsuperscript{3}China Telecom\qquad
    \textsuperscript{4}Huazhong University of Science and Technology}\\[8pt]
  {\small Code: \href{https://github.com/ModelTC/LightLLM}%
    {\nolinkurl{https://github.com/ModelTC/LightLLM}}}%
}

\date{}

\begin{document}

\maketitle

\begin{abstract}
Speculative decoding reduces sequential target-model passes, but a fixed
speculative workload can become counterproductive as candidate acceptance and
serving load change.
Existing dynamic methods adapt proposal structure, candidate allocation, or
serving execution, yet remain restricted by a shared configuration, a given
verification capacity, a particular candidate organization, or a specialized
pipeline.
We present \method, a training-free framework that formulates dynamic
speculative decoding as a closed-loop online scheduling problem, continuously
balancing committed progress against the measured costs of drafting and
verification.
A runtime-aware value model estimates execution time per committed token by
combining measured draft and verification costs with an exponential moving
average of batch-level committed progress, avoiding unstable per-request
acceptance prediction.
Based on this model, a budget-then-fill scheduler separately selects the current
verification budget and next draft configuration under their asymmetric costs,
then uses token-level prefix-survival scores to assign the chosen verification
capacity to promising prefix-valid candidates.
Observed batch progress continuously updates the value estimate, using
measured execution-cost tables.
To realize these decisions without serializing the decode pipeline, \method
prepares budget-dependent execution shapes one step ahead during draft
generation and performs only lightweight GPU-side candidate binding after draft
outputs become available.
We implement \method in LightLLM with support for integrated MTP modules,
autoregressive drafters, and parallel-block drafters.
Across diverse models, workloads, proposal mechanisms, and serving conditions,
\method improves request throughput by up to 69\% over fixed static baselines,
10.3\% over a per-setting oracle static baseline, and 16.8\% over the dynamic
baseline ECHO.
\end{abstract}

\section{Introduction}
\label{sec:introduction}

Large language models (LLMs) increasingly power interactive and generative applications~\cite{guo2025deepseek, yao2022react, chen2025pre3, hu2026smartthinkerprogressivechainofthoughtlength, chen2026vistar, jaech2024openai, zeng2026glm}, where efficient autoregressive decoding is critical to serving
performance~\cite{orca,vllm,gong2025pastfuture,chen2026tokenflow,du2026c,xu2026deepseek,zheng2024sglang}.
Because each decoding step produces only one token per request, autoregressive decoding has low arithmetic intensity at small batch sizes and is often memory-bandwidth bound.
Speculative decoding mitigates this bottleneck by having a lightweight drafter propose several candidate tokens for parallel verification by the target model~\cite{pmlr-v202-leviathan23a,li2025eagle3scalinginferenceacceleration,mamou2024dynamicspeculationlookaheadaccelerates,xu2026bubblespec,mimoultraspeed}.
During verification, candidates are accepted in order until the first rejection, and all accepted candidates are committed to the output.
When multiple candidates are accepted, a single target-model pass can advance generation by several tokens, reducing the number of sequential decoding passes.

However, this speedup is not free: generating candidates incurs additional draft computation, while verifying them requires the target model to process more tokens in each decoding step.
This tradeoff changes as serving load and candidate acceptance vary.
Under heavier serving load, the target model typically operates on larger decode batches, increasing the marginal cost of verifying additional candidates.
Meanwhile, the accepted prefix length depends on the prompt and the evolving decoding context: one verification step may accept several candidates, while another may stop after an early rejection.
Consequently, a fixed speculative workload may help under one serving condition but introduce unnecessary computation under another.

\begin{figure}
    \centering
    \includegraphics[width=0.74\textwidth,keepaspectratio]{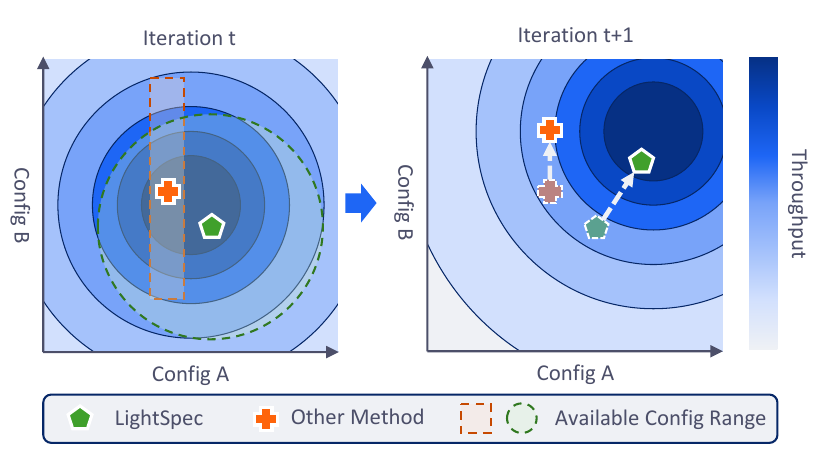}
    \caption{LightSpec follows the shifting throughput optimum beyond
    restricted configuration ranges.}
    \label{fig:compare}
\end{figure}

Dynamic speculative decoding should therefore be
\textbf{\emph{performance-resilient}}: it should preserve its throughput
advantage as serving load and candidate acceptance evolve.
Existing work adapts speculative execution at different levels.
Proposal-oriented methods change draft length or candidate structure
~\cite{huang2025specdecboostingspeculativedecoding,liu2025pearl,hu2026echoelasticspeculativedecoding}; verification-allocation methods select candidates across requests
~\cite{wu-etal-2025-tetris,hu2026echoelasticspeculativedecoding}; coordinated serving methods incorporate workload conditions or
jointly control multiple speculation decisions~\cite{liu2025turbospecclosedloopspeculationcontrol,huang2025specdec}; and
execution-integrated methods embed adaptation into specialized Draft--Verify
pipelines~\cite{liu2025pearl,hu2026echoelasticspeculativedecoding}.
However, each covers only part of the end-to-end control loop, with decisions
limited by a shared configuration, a given verification capacity, a particular
candidate organization, or a specialized pipeline.
Figure~\ref{fig:compare} illustrates the resulting challenge: as serving
conditions shift the throughput-optimal operating point, a restricted method
may remain confined to a stale configuration region.
Performance resilience instead requires coordinating Draft sizing, Verify
sizing, request-level allocation, and physical execution as distinct decisions.

To address this gap, we present \method, a training-free framework that enables performance-resilient dynamic speculative decoding through runtime-aware, feedback-driven scheduling.
\method evaluates each draft--verification workload by its expected end-to-end execution time per output token, combining measured execution costs with the expected number of tokens produced across the batch.
Rather than predicting the highly variable accepted prefix length of each request, \method aggregates accepted tokens across the batch and tracks their expected total with a lightweight exponential moving average.
Each observed batch outcome is fed back into subsequent decisions, allowing different drafting and verification workloads to be compared online without additional training or a specialized acceptance predictor.

Using these runtime estimates, \method introduces a two-stage \emph{budget-then-fill} scheduler that separates workload sizing from candidate selection.
At the coarse-grained level, the Budget stage separately selects current Verify
capacity and plans next-iteration Draft supply from runtime feedback and costs.
By accounting for their cost asymmetry, \method can provision candidates more aggressively when drafting is inexpensive while limiting costly target-model verification to workloads expected to yield sufficient accepted tokens.
At the fine-grained level, the Fill stage uses current token probabilities to allocate the selected verification budget across promising candidate prefixes.
This separation lets historical runtime feedback determine workload size while current token-level information determines candidate selection.

The coarse-grained budget decision depends only on previously observed runtime statistics, whereas fine-grained filling requires the current candidate probabilities.
This separation allows \method to select current Verify capacity, plan the next
Draft configuration, and prepare budget-dependent metadata during draft
generation, leaving only candidate binding after draft outputs become available.
This one-step-ahead design keeps most scheduling and input preparation off the decode critical path, preserving CPU--GPU overlap and converting workload reductions into end-to-end throughput gains.
We implement \method in LightLLM with a unified interface for integrated MTP modules, autoregressive drafters, and parallel drafters.
Across diverse models, datasets, draft mechanisms, and serving conditions,
\method improves serving throughput by up to 69\% over fixed static baselines
and 16.8\% over ECHO while leaving the underlying target-model verification and
token-acceptance rules unchanged.

In summary, this paper makes the following contributions:
\begin{itemize}[leftmargin=9pt,topsep=0pt]

\item %
We formulate dynamic speculative decoding as runtime-aware feedback scheduling
and combine batch-level output estimates with measured Draft and Verify costs.

\item %
We propose a \emph{budget-then-fill} scheduler that separately selects current
Verify capacity and the next Draft configuration under asymmetric costs, then
fills the capacity using token-level scores.

\item %
We design a one-step-ahead execution mechanism that overlaps budget selection and input preparation with draft generation, keeping dynamic scheduling off the decoding critical path.

\item %
We implement \method in LightLLM with support for integrated MTP modules, autoregressive drafters, and parallel drafters, achieving up to 69\% higher throughput than fixed static baselines and 16.8\% higher throughput than the dynamic baseline ECHO across diverse serving settings.

\end{itemize}

\section{Preliminaries and Motivation}
\label{sec:background}

\subsection{Speculative Decoding}

\begin{figure}[t!]
    \centering
    \includegraphics[width=0.94\textwidth,keepaspectratio]{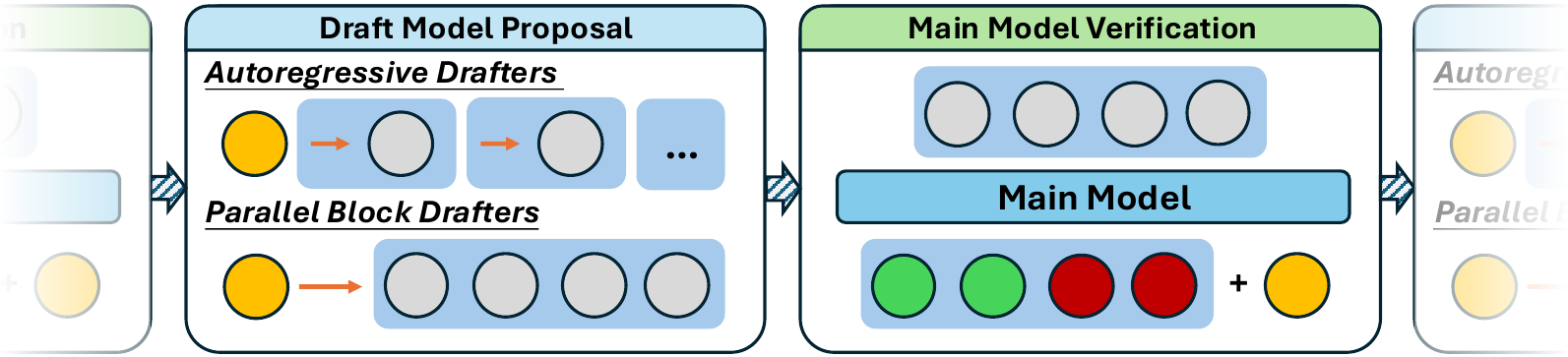}
    \caption{Speculative decoding with autoregressive and parallel-block
    proposal mechanisms.}
    \label{fig:speculative_decoding}
\end{figure}

Speculative decoding uses a lightweight draft mechanism to propose candidate
tokens and verifies them in parallel with the target model, as illustrated in
Figure~\ref{fig:speculative_decoding}.
Because candidates are accepted as a consecutive prefix, if $\ell$ draft
tokens are accepted, one target-model invocation advances the request by
$1+\ell$ tokens. Under standard lossless verification, this retains the target
model's decoding distribution.
We refer to $\ell$ as the \emph{accepted length} and $1+\ell$ as the
\emph{committed-token progress}.

Draft mechanisms mainly differ in how candidates are generated.
Autoregressive drafters, such as EAGLE~\cite{li2025eagle3scalinginferenceacceleration}, extend proposals sequentially;
parallel-block methods, such as DFlash~\cite{chen2026dflashblockdiffusionflash}, generate multiple candidates
in one draft invocation; and integrated multi-token prediction modules predict
several future positions directly from target-model representations~\cite{cai2024medusa,pmlr-v235-gloeckle24a}.

\noindent $\blacktriangleright$ \textbf{\underline{Analysis}}:
Despite their different proposal mechanisms, speculative decoding systems share two main sources of computation: candidate generation by the draft mechanism and candidate verification by the target model.
Serving efficiency therefore depends on coordinating the draft and verification workloads.

\subsection{Speculative Waste under Static Budgets}
\label{sec:speculative_waste}
Speculative decoding accelerates generation when one target-model verification
commits multiple tokens, but only accepted draft tokens contribute additional
committed-token progress.
Let $K$ denote the fixed per-request speculative budget, corresponding to depth
for chain-shaped proposals.
For a batch of $N$ active requests, the draft mechanism generates up to $NK$
candidate tokens, while the target model processes up to $N(K+1)$ token positions: one mandatory position per request and up to $K$ speculative positions.
Applying the same $K$ to every request and iteration assumes that one budget
suits all requests and runtime conditions.
After a rejection, the remaining successors cannot advance generation, although
their generation cost has been incurred and they may still occupy verification
capacity.
We refer to this ineffective computation as \emph{speculative waste}, including \emph{draft waste} from generating candidates that are not accepted and \emph{verification waste} from processing successor positions beyond the first rejection.

\begin{figure}[t!]
\centering
\includegraphics[width=0.62\textwidth,keepaspectratio]{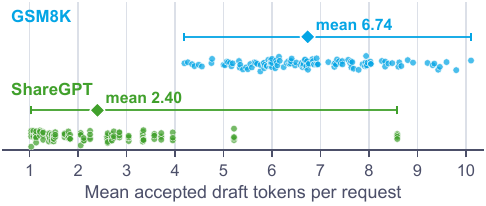}
\caption{
\textbf{Speculative utility varies across requests.}
}
\label{fig:request_acceptance_heterogeneity}
\end{figure}

\begin{figure}[t!]
\centering
\includegraphics[width=0.58\textwidth,keepaspectratio]{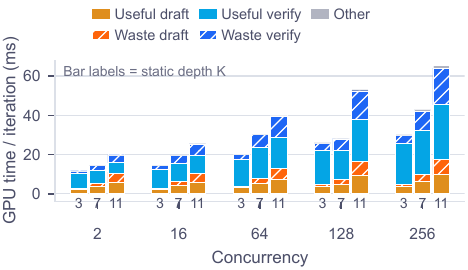}
\caption{
\textbf{Resource waste under fixed speculation budgets.}
}
\label{fig:static_verification_waste}
\end{figure}

\mypara{Static budgets ignore request-level acceptance heterogeneity}
Accepted lengths vary with the prompt, current context, and evolving output.
As Figure~\ref{fig:request_acceptance_heterogeneity} shows, a uniform budget
therefore over-allocates computation to requests that reject early while
limiting the progress available to requests with longer accepted prefixes.
Figure~\ref{fig:static_verification_waste} shows that increasing the fixed
depth from 3 to 7 or 11 introduces additional draft and verification work, but
only part becomes useful progress; the remainder consumes GPU time without
advancing generation.

\begin{figure}[t!]
\centering
\includegraphics[width=0.58\textwidth,keepaspectratio]{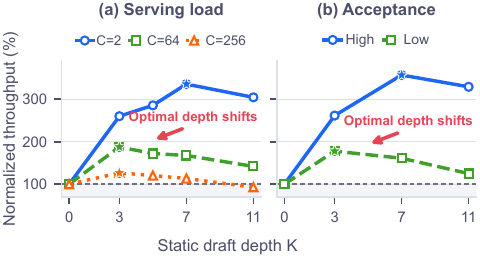}
\caption{
\textbf{Optimal fixed depth shifts with runtime conditions.}
}
\label{fig:static_depth_acceptance_profile}
\end{figure}

\mypara{Runtime conditions shift the throughput-optimal budget}
Serving concurrency determines the cost of additional verification: GPU
headroom may absorb speculative tokens at low concurrency, whereas their cost
accumulates across requests and competes with mandatory decoding at high
concurrency.
Accepted length determines the benefit: longer prefixes make deeper speculation
useful, whereas shorter prefixes leave more candidates ineffective.
Figure~\ref{fig:static_depth_acceptance_profile} confirms that these factors
shift the throughput-optimal depth.
Deeper speculation performs well at low concurrency or with longer accepted
prefixes, while shallower speculation becomes preferable as contention
increases or accepted prefixes shorten.
No fixed global depth is therefore optimal across runtime conditions.

\noindent $\blacktriangleright$ \textbf{\underline{Observation}}:
Static speculation ignores both request-level acceptance heterogeneity and changing system-level costs.
Neither a uniform per-request allocation nor a fixed global budget can remain efficient as acceptance behavior and serving load change.

\subsection{From Dynamic Speculation to Tangible Serving Benefit}
\label{sec:motivation_dynamic_speculation}

\label{sec:dynamic_speculation_gap}

The preceding observations motivate dynamic speculation, but changing a
speculation parameter does not by itself guarantee robust serving performance.
We call a system \emph{adaptive} if it changes some speculation decision at
runtime, and \emph{performance-resilient} if it preserves its throughput
advantage as both candidate acceptance and serving load evolve.
An adaptive policy may still lose this advantage when the decisions it can
change are coupled, incomplete, or costly to realize.

\mypara{Existing methods adapt different parts of speculative execution}
Existing methods adapt different parts of speculative decoding.
Proposal-oriented methods adjust draft length or candidate structure
~\cite{huang2025specdecboostingspeculativedecoding,liu2025pearl,hu2026echoelasticspeculativedecoding}, but commonly use the resulting
configuration to determine both Draft and Verify workloads.
Allocation-oriented methods select promising candidates across requests
~\cite{wu-etal-2025-tetris,hu2026echoelasticspeculativedecoding}, but allocating a verification capacity does not
determine how large that capacity should be.
Serving-oriented systems further incorporate workload information or coordinate
multiple decisions, as in SmartSpec, AdaSpec, ECHO, and Learning to Draft
~\cite{liu2025turbospecclosedloopspeculationcontrol,huang2025specdec,hu2026echoelasticspeculativedecoding,zhang2026learningtodraft}.
These approaches are adaptive, but each considers only part of the changing
serving environment or expresses its decisions through a shared configuration,
a particular candidate organization, or a trained policy.

Performance resilience instead requires continuously tracking the operating
point that reflects both speculative progress and runtime cost.
Candidate acceptance changes with the evolving decoding context, while Draft
and Verify costs change as requests enter and leave the serving batch.
The same speculative workload may therefore improve throughput in one iteration
but introduce excessive computation in another.
The scheduler must repeatedly compare the expected output of a workload with
its measured Draft and Verify costs, motivating the runtime-aware, training-free
value estimation.

Acting on this value requires several distinct scheduling decisions.
Draft and Verify need separate budgets because their costs respond differently
to serving load, while the verification capacity must be allocated across
requests with heterogeneous candidates.
These decisions also use information available at different times: workload
sizing can rely on historical runtime feedback, whereas candidate allocation
uses the current Draft outputs.
They should therefore be separated: select Verify capacity for available
candidates, plan subsequent Draft supply, and then fill that capacity with
promising candidate prefixes.

\mypara{Post-draft scheduling conflicts with the serving execution flow}
A third class, \emph{execution-integrated adaptation}, brings dynamic decisions
into the serving pipeline.
PEARL~\cite{liu2025pearl} overlaps Draft and Verify within an adaptive pipeline, while FASER~\cite{chen2026faser}
combines per-request adaptation and verification pruning with spatially
multiplexed execution.
These systems demonstrate that scheduling and execution must be co-designed,
but their integration is built around particular pipeline organizations.
A common runtime path is still needed to materialize independently changing
Draft and Verify workloads across different drafter structures.

The central difficulty is that fine-grained candidate selection depends on
probabilities produced by the current draft computation.
If physical workload sizing also depends on this information, execution becomes:
$
\textsc{Draft}
\rightarrow
\textsc{Schedule}
\rightarrow
\textsc{Prepare}
\rightarrow
\textsc{Verify}.
$
Workload compaction, metadata construction, and input-shape selection must then
wait for Draft, placing adaptation overhead on the decoding critical path and
disrupting CPU--GPU overlap.

Avoiding this serialization requires separating decisions that depend only on
prior runtime feedback from those that require the current draft outputs.
Aggregate workload sizes should be available early enough for the associated
preparation to overlap with draft generation, leaving only candidate-dependent
selection after Draft completes.
The runtime must then translate the resulting schedule into smaller physical
GPU workloads without sacrificing the existing overlap.

\noindent $\blacktriangleright$ \textbf{\underline{Conclusion}}:
End-to-end resilience therefore spans three layers:
workload sizing, request-level allocation, and runtime materialization.
Budget-then-Fill coordinates the first two, while early budgeting and late
binding preserve their benefit in the serving execution pipeline.

\begin{figure*}[t!]
    \centering
    \includegraphics[width=0.95\textwidth,keepaspectratio]{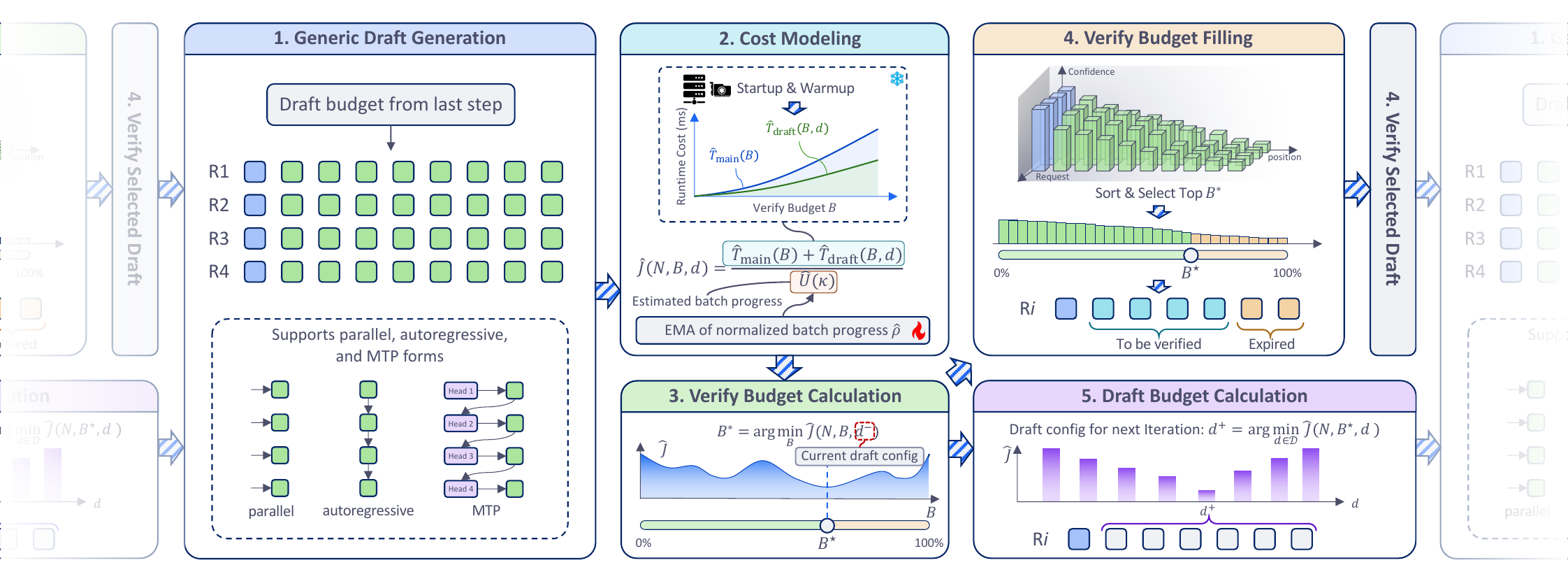}
    \caption{\method Workflow Overview.}
    \label{fig:overview}
\end{figure*}
\section{\method Framework}
\label{sec:method}

\subsection{Framework Overview}
\label{sec:overview}
Figure~\ref{fig:overview} presents the overall framework of \method.
To remain performance-resilient as its workload changes, a speculative serving
system must track the current benefit--cost operating point and adapt its Draft
and Verify workloads accordingly.
We formulate a closed loop that selects current Verify work, plans subsequent
Draft supply, fills the selected capacity, and materializes each decision
without disrupting the serving pipeline.
\method realizes this loop through three tightly connected components.

\begin{itemize}[leftmargin=9pt,topsep=0pt]
\item First, a runtime-aware value model tracks the current operating point by
combining measured Draft and Verify costs with batch-level speculative
progress, and updates its estimates from serving outcomes without training.

\item Second, a budget-then-fill scheduler separately selects current Verify
work and the next Draft configuration, then assigns the selected capacity to
prefix-valid candidates.

\item Finally, a one-step-ahead execution mechanism overlaps budget selection
and workload preparation with draft generation, while GPU-side late binding
materializes each adapted schedule as smaller physical workloads.
\end{itemize}

\subsection{Problem Formulation and Training-Free Value Estimation}
\label{sec:modeling}

The budget stage must reassess profitable Draft and Verify workloads as serving
conditions change and before exact in-flight candidates become available.
We formulate a shared runtime objective for the two workloads and estimate its
expected progress using training-free batch-level feedback.

\subsubsection{\textbf{Problem formulation}}

We represent a runtime configuration as $\kappa=(N,B,d)$, where $N$ is the
number of active requests, $B$ is the physical number of rows processed by
target-model verification, and $d$ is the draft configuration.
Depending on the draft mechanism, $d$ may represent an autoregressive depth, a
parallel proposal size, or another mechanism-specific configuration.
Here, $d$ controls the candidate supply, while $B$ controls how much of that
supply is consumed by verification.
The concrete candidates occupying the $B-N$ speculative rows are selected by
the fill stage in Section~\ref{sec:scheduling}.

\method evaluates each configuration by its expected execution time per
committed token:
\begin{equation}
\widehat J(\kappa)
=
\frac{
    \widehat T_{\mathrm{main}}(B)
    +
    \widehat T_{\mathrm{draft}}(N,d)
}{
    \widehat U(\kappa)
},
\label{eq:runtime_value}
\end{equation}
where $\widehat T_{\mathrm{main}}$ and
$\widehat T_{\mathrm{draft}}$ are the measured verification and draft costs,
and $\widehat U(\kappa)$ is the expected committed-token progress.
By explicitly modeling both costs, this objective captures the central
scheduling tradeoff: increasing $d$ exposes more candidate options but incurs
additional draft computation, whereas increasing $B$ may commit more tokens
but enlarges the target-model workload.
Because $N$ captures active serving load and $\widehat U(\kappa)$ tracks
progress under the observed acceptance behavior, the preferred $(B,d)$ changes
when either factor shifts.
The scheduler evaluates distinct Draft and Verify decisions with a common
end-to-end objective instead of coupling them through one shared depth.

Execution costs can be measured from the physical runtime shapes.
The remaining challenge is estimating $\widehat U(\kappa)$ without a trained
acceptance predictor or the exact current draft results.

\subsubsection{\textbf{Training-free batch-level value estimation}}

Predicting each request's accepted length is unnecessary and unstable because
request-level outcomes vary sharply across decoding contexts, whereas the
scheduler evaluates an aggregate physical workload.
At iteration $t$, let $X_{i,t}$ denote the accepted speculative tokens from
request $i$.
\method directly observes
\begin{equation}
U_t=N_t+\sum_{i=1}^{N_t}X_{i,t},
\qquad
\widetilde{\rho}_t=\frac{U_t}{B_t},
\label{eq:batch_progress}
\end{equation}
where $\widetilde{\rho}_t$ measures the committed progress delivered by each
physical verification row.

\begin{figure}
    \centering
     \includegraphics[width=0.74\textwidth,keepaspectratio]{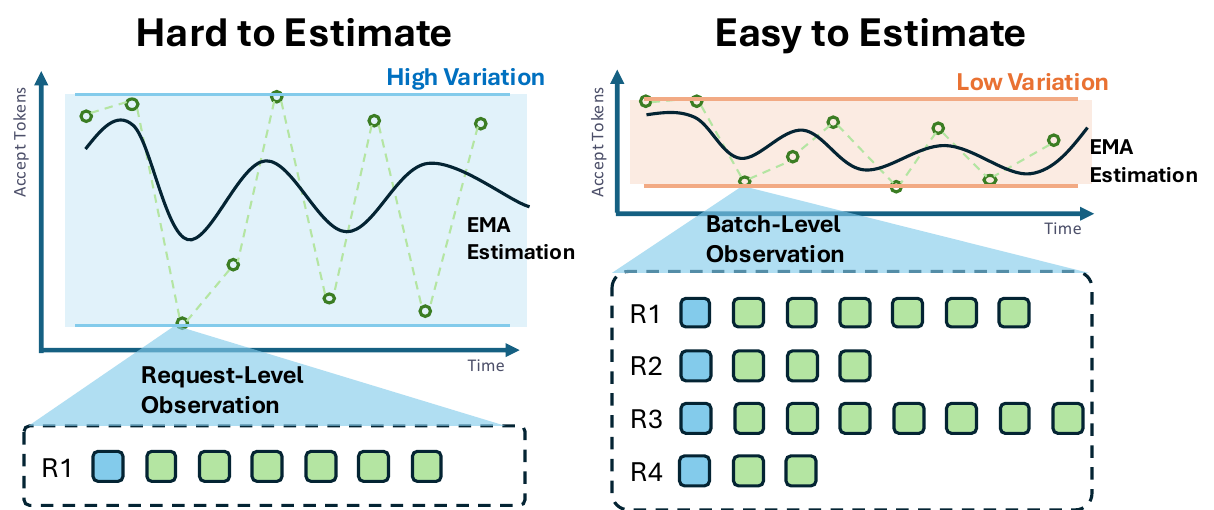}
    \caption{Batch aggregation reduces request-level variance, enabling stable EMA-based progress estimation.}
    \label{fig:batch_estimation}
\end{figure}

The key intuition is that batch aggregation does not make individual requests
more predictable; it makes the aggregate quantity required by the scheduler
more predictable.
Under conditionally independent request outcomes and
$X_{i,t}\in[0,d_{\max}]$,
\begin{equation}
\operatorname{Var}
\left(
    \widetilde{\rho}_t\mid\kappa
\right)
\leq
\frac{N d_{\max}^{2}}{4B^{2}}.
\label{eq:batch_progress_variance}
\end{equation}
Since $B\geq N$, the variance decreases as serving concurrency grows; the
derivation is provided in
Appendix~\ref{app:batch_progress_variance}.
As illustrated in Figure~\ref{fig:batch_estimation}, highly variable
request-level outcomes therefore become a substantially smoother batch-level
signal.

This variance reduction makes lightweight temporal estimation effective.
\method applies EMA to the stabilized batch observation and converts it into
expected committed progress:
\begin{equation}
\widehat{\rho}_t(\kappa)
=
\beta\widehat{\rho}_{t-1}(\kappa)
+
(1-\beta)\widetilde{\rho}_t,
\qquad
\widehat U(\kappa)
=
\operatorname{clip}
\left(B\widehat{\rho}(\kappa),N,B\right).
\label{eq:batch_progress_ema}
\end{equation}
Here, $\beta$ balances responsiveness to workload changes against robustness
to residual variation.
\ifdefined\LightSpecTechnicalReport
For unobserved configurations, the implementation uses depth-wise prefix
survival estimated from full-width batches, then replaces this fallback with
configuration-specific feedback (Appendix~\ref{app:implementation}).
\else
For sparsely observed configurations, \method initializes the estimate from
nearby runtime shapes and gradually replaces it with configuration-specific
feedback.
\fi

Substituting Equation~\ref{eq:batch_progress_ema} into
Equation~\ref{eq:runtime_value} provides a continuously updated workload value
for the budget stage.
Section~\ref{sec:scheduling} next combines this batch-level estimate with
token-level confidence to form a closed-loop budget-then-fill scheduler.

\subsection{Budget-then-Fill Speculative Scheduling}
\label{sec:scheduling}

Performance resilience across changing workloads requires two coordinated
decisions.
\begin{itemize}[leftmargin=9pt,topsep=0pt]
\item At the \textbf{\textit{coarse-grained level}}, the scheduler determines
the physical workloads of draft generation and target-model verification.
It tracks the current operating point using active concurrency, historical
batch-level progress, and the measured execution costs modeled in
Section~\ref{sec:modeling}.

\item At the \textbf{\textit{fine-grained level}}, the scheduler determines
which candidate tokens occupy the selected verification capacity.
It uses current token-level probabilities to account for candidate
heterogeneity within the batch.
\end{itemize}

\noindent
\method accordingly adopts a \emph{budget-then-fill} design.
The Budget stage uses batch-level feedback to coordinate Draft supply and
Verify consumption, whereas the Fill stage uses current token confidence to
compose the selected verification workload.
The two stages are solved sequentially: Budget determines the physical
workloads without current candidate probabilities, and Fill assigns candidates
without changing their physical sizes.

\subsubsection{\textbf{Feedback-guided budget coordination}}

Let $d_t$ denote the draft configuration producing the current candidate pool
and let $B_t$ denote the physical verification workload.
The two variables control different but interdependent resources:
$d_t$ determines how many candidates are supplied, while $B_t$ determines how
much of this supply is consumed.
Crucially, the two budgets have asymmetric marginal costs: changing $d_t$
changes candidate-generation cost and supply, whereas changing $B_t$ enlarges
the physical target-model workload.
They are therefore optimized as distinct, temporally separated variables under
the same end-to-end objective.

Given the current candidate pool, \method selects the verification budget as
\begin{equation}
B_t^{\star}
=
\arg\min_{B\in\mathcal B(N_t,d_t)}
\widehat J(N_t,B,d_t),
\label{eq:verify_budget_optimization}
\end{equation}
where $\mathcal B(N_t,d_t)$ contains the physical workloads supported by the
available candidates and serving runtime.
A larger $B$ is selected only when its expected committed progress compensates
for the additional target-model execution time.
The verification workload therefore expands when additional rows improve
end-to-end efficiency and contracts when they reduce actual throughput.

Using the same value model, \method selects the next draft configuration as
\begin{equation}
d_{t+1}^{\star}
=
\arg\min_{d\in\mathcal D}
\widehat J(N_t,B_t^{\star},d),
\label{eq:draft_budget_optimization}
\end{equation}
where $\mathcal D$ contains the configurations supported by the draft
mechanism.
Because Draft is substantially cheaper than target-model verification, deeper
drafting can be profitable when historical verification outcomes show that
additional candidates frequently contribute committed progress.
When deeper candidates provide little useful progress, their generation cost
instead causes the draft budget to contract.

The two decisions form a closed loop: the Draft budget bounds the supply
available to Verify, while the selected verification workload and its accepted
progress guide future supply.
\ifdefined\LightSpecTechnicalReport
After each iteration, observed batch progress refines $\widehat U(N,B,d)$,
which is combined with the measured execution-cost tables in the value model.
\else
After each iteration, $\widehat U(N,B,d)$ and measured execution times update
the value model.
\fi
As concurrency or acceptance behavior changes, the model re-evaluates the
available configurations and moves both budgets toward the new operating point.

\subsubsection{\textbf{Confidence-guided token filling}}

After $B_t^{\star}$ is determined, the Fill stage assigns candidates to its
$B_t^{\star}-N_t$ speculative rows.
For candidate $j$ of request $i$, \method computes the prefix-survival score
$
s_{i,j}
=
\prod_{r=1}^{j}p_{i,r},
\label{eq:prefix_survival_score}
$
where $p_{i,r}$ is the corresponding conditional token confidence.
It selects the highest-scoring candidates subject to prefix validity.
Since $s_{i,j}\leq s_{i,j-1}$, earlier candidates are naturally prioritized
within each request prefix.

Fill determines only which candidates occupy the selected capacity.
Its realized accepted progress is subsequently aggregated into the historical
feedback used by future Budget decisions.
Crucially, only Fill requires the probabilities of the in-flight candidates;
the coarse budgets can be determined earlier from batch-level feedback.
Section~\ref{sec:runtime} exploits this separation to prepare physical
workloads during draft generation and bind concrete candidates afterward.

\subsection{One-Step-Ahead Fully Overlapped Execution}
\label{sec:runtime}

\begin{figure}[t]
    \centering
    \includegraphics[width=0.66\textwidth,keepaspectratio]{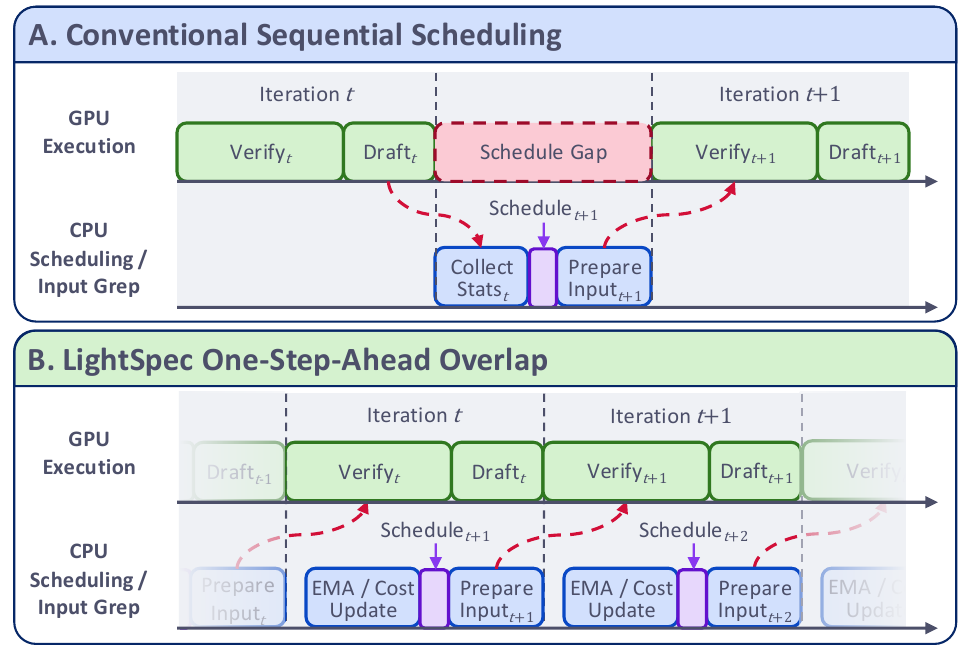}
    \caption{Conventional post-draft scheduling and \method's one-step-ahead
overlap.}
    \label{fig:one_step_overlap}
\end{figure}

Figure~\ref{fig:one_step_overlap} contrasts the two execution timelines.
In conventional dynamic scheduling, the physical verification shape cannot be
determined until current draft probabilities become available.
As shown in Figure~\ref{fig:one_step_overlap}(a), statistics update, budget
selection, and input preparation are therefore serialized between
$\textsc{Draft}_t$ and $\textsc{Verify}_{t+1}$, leaving a GPU scheduling gap.
\method removes this gap by exploiting Budget-then-Fill: Budget determines
physical shapes from historical feedback before current candidate identities
are known, while Fill binds those identities after Draft.
This separation moves shape-dependent CPU work into the current GPU execution
window, as shown in Figure~\ref{fig:one_step_overlap}(b).

\subsubsection{\textbf{One-step-ahead shape preparation}}

\ifdefined\LightSpecTechnicalReport
The one-step-ahead design uses available verification feedback to plan future
workloads before their candidate identities are known. Historical batch
progress and profiled execution costs determine physical capacities; the
current proposal scores are needed only for filling those capacities.
This dependency separation permits shape-dependent CPU work to overlap with
GPU execution, as illustrated in Figure~\ref{fig:one_step_overlap}.
New observations refine subsequent schedules without changing a committed
plan. The concrete backend retains synchronization for request alignment,
verification, and post-processing, so the realized overlap is
implementation-dependent. Appendix~\ref{app:implementation} specifies these
boundaries for the documented code snapshot.
\else
Once $\textsc{Verify}_t$ finishes, its accepted progress and measured execution
costs become available.
While the GPU executes $\textsc{Draft}_t$, the CPU updates the EMA and cost
tables, selects the budget for $\textsc{Verify}_{t+1}$, separately plans the
subsequent Draft configuration, and prepares their shape-dependent metadata.
The planner commits only the physical capacities, rather than predicting the
exact accepted length or candidate identities.
New outcomes refine later schedules without invalidating the workload already
prepared for iteration $t+1$.

By the time $\textsc{Draft}_t$ completes, the physical shapes for the next
Verify and Draft are ready.
Only candidate-dependent filling remains, after which
$\textsc{Verify}_{t+1}$ can launch without a CPU scheduling round trip.
Thus, one-step-ahead execution overlaps both budget selection and input
preparation with ongoing GPU work, removing the scheduling gap in
Figure~\ref{fig:one_step_overlap}(a).
\fi

\subsubsection{\textbf{GPU-side late candidate binding}}
The prepared verification shape determines how many rows will execute, while
their token identities become available only after Draft.
\ifdefined\LightSpecTechnicalReport
A Triton kernel computes prefix-survival scores, GPU top-$k$ selects the rows,
and a compaction kernel packs their token IDs and required execution metadata.
\else
A Triton operator computes prefix-survival scores, selects prefix-valid
candidates under the prepared budget, and compacts their token IDs and required
execution metadata directly into the prepared buffers.
\fi
Keeping this operation on the GPU avoids a host-side synchronization.

\subsubsection{\textbf{Dynamic physical execution}}
Because different requests contribute different verification lengths,
\method constructs variable-length FlashAttention-3 metadata directly on the
GPU.
It also pre-captures CUDA Graphs for a discrete set of target- and draft-model
shapes and maps each selected budget to an existing graph.
The resulting execution processes only the selected physical rows rather than
masking candidates inside a fixed-size workload.

Together, one-step-ahead preparation, GPU-side late binding, and dynamic-shape
execution align the coarse-to-fine scheduling dataflow with the serving
execution flow.
They preserve full execution overlap while translating dynamic budgets into
actual GPU-time savings rather than scheduling overhead or logically masked
computation.

\section{Experiment}
\label{sec:experiment}

\subsection{Experiment Setup}
\label{sec:exp_setup}

\noindent $\blacktriangleright$ \textbf{Implementation.}
We implement \method in LightLLM with approximately 3K lines of Python,
including an online cost model, Budget-then-Fill scheduling, GPU-side candidate
selection and compaction, and one-step-ahead workload preparation.
All experiments are conducted on NVIDIA H200 GPUs with CUDA 13.0.
For the end-to-end evaluation, the maximum output length is 1,024 tokens.
Unless otherwise specified, each main experiment is warmed up twice and then
run three times, and we report the mean result.

\noindent $\blacktriangleright$ \textbf{Models.}
We evaluate \method across model scales and speculative proposal mechanisms:
Qwen3-4B, Qwen3-8B, and Qwen3-14B~\cite{yang2025qwen3} with both the autoregressive EAGLE-3~\cite{li2025eagle3scalinginferenceacceleration} drafter
and the parallel-block DFlash~\cite{chen2026dflashblockdiffusionflash} drafter; Qwen3-235B-A22B with EAGLE-3 under
tensor parallelism 4; and Qwen3.5-27B~\cite{qwen3.5} with its integrated MTP heads.

\noindent $\blacktriangleright$ \textbf{Datasets.}
We evaluate five datasets spanning diverse generation tasks:
ShareGPT~\cite{sharegpt2023} for open-ended conversation, MT-Bench~\cite{zheng2023judging} for multi-turn instruction following,
MMLU~\cite{hendrycks2021measuring} for multi-domain knowledge and reasoning, PubMedQA~\cite{jin-etal-2019-pubmedqa} for biomedical question answering, and AIME25 for mathematical reasoning.

\noindent $\blacktriangleright$ \textbf{Baselines.}
We compare our \method against both static and dynamic baselines.
\begin{itemize}[leftmargin=9pt,topsep=0pt,itemsep=0pt]
\item \emph{Static:} autoregressive decoding, EAGLE-3, DFlash, and integrated
MTP with fixed proposal configurations.
\item \emph{Dynamic:} Oracle Static, an oracle baseline that selects the
best measured fixed proposal depth from $\{1,3,7,11\}$ for each
model--dataset--concurrency setting; and
ECHO~\cite{hu2026echoelasticspeculativedecoding}, which
dynamically allocates candidate capacity within each batch.
\end{itemize}

\noindent $\blacktriangleright$ \textbf{Metrics.}
We report three groups of metrics.
\begin{itemize}[leftmargin=9pt,topsep=0pt,itemsep=0pt]
\item \emph{Serving performance} includes request throughput, output-token
throughput, and speedup over autoregressive decoding.
\item \emph{Speculation efficiency} includes mean accepted tokens (\textsc{MAT}),
 physical verification rows, and the physical draft-token acceptance rate,
which jointly characterize useful progress and speculative workload.
\item \emph{Runtime overhead} includes per-phase GPU time and CPU-visible
synchronization, measuring the overheads of scheduling, candidate selection,
and pipeline overlap.
\end{itemize}

\subsection{End-to-End Performance}
\label{sec:exp_e2e}

\begin{figure}[t!]
    \centering
    \includegraphics[width=0.82\textwidth,keepaspectratio]{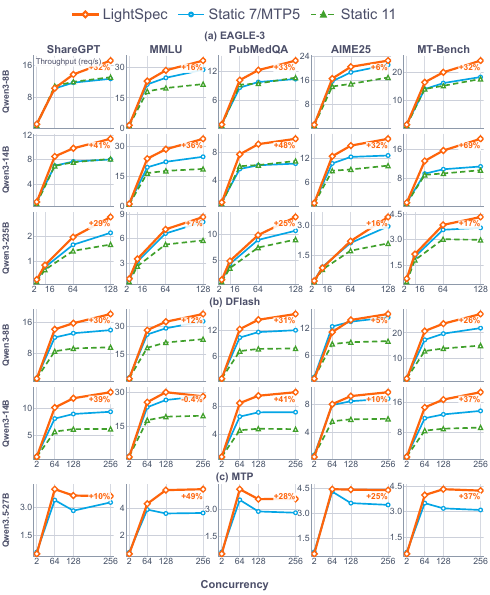}
    \caption{Request throughput across EAGLE-3, DFlash, and integrated MTP.}
    \label{fig:currency_throughput}
\end{figure}

\begin{figure}[t!]
    \centering
    \includegraphics[width=0.78\textwidth,keepaspectratio]{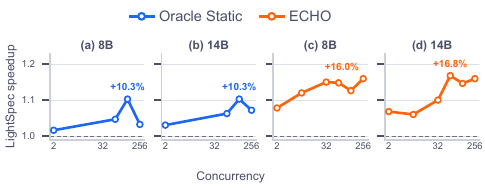}
    \caption{LightSpec speedup over oracle-static and ECHO scheduling baselines.}
    \label{fig:dynamic-baselines}
\end{figure}

\mypara{Experiment setting}
We evaluate end-to-end request throughput across multiple models, workloads,
draft mechanisms, and serving concurrencies.
The static baselines use fixed proposal depths from $\{7,11\}$ for EAGLE-3
and DFlash, together with fixed integrated-MTP configurations.
We additionally compare against Oracle Static, which selects the best measured
static configuration from $\{1,3,7,11\}$ for each model--workload--concurrency tuple, and ECHO, an
online scheduler that reallocates candidate capacity within each batch.
Figures~\ref{fig:currency_throughput} and~\ref{fig:dynamic-baselines} report the
results.

\mypara{Performance}
Figure~\ref{fig:currency_throughput} shows that no fixed proposal depth performs
consistently well across serving conditions.
Deeper speculation can exploit idle capacity at low concurrency, but its draft
and verification overhead increasingly competes with mandatory decoding as
concurrency grows.
For example, static integrated MTP is 16--18\% faster at concurrency 2, whereas
\method outperforms it by 10--49\% across the five workloads at concurrency 256.

The advantage remains when comparing against stronger per-setting and online
baselines.
As shown in Figure~\ref{fig:dynamic-baselines}(a--b), \method exceeds Oracle
Static by up to 10.3\% on both Qwen3-8B and Qwen3-14B.
Across individual static configurations, its maximum gains reach 33\% and 69\%
with EAGLE-3, and 31\% and 41\% with DFlash, respectively.
The gains also extend to Qwen3-235B-A22B, where \method improves over Oracle
Static EAGLE-3 by 7--29\% at concurrency 128.
Compared with ECHO, Figure~\ref{fig:dynamic-baselines}(c--d) shows consistent
improvements of 6.0--16.8\% across both model sizes and all tested
concurrencies.

\mypara{Takeaway}
Static speculation can be competitive when GPU capacity is underutilized, but
its efficiency degrades under contention.
By adapting both the total speculative workload and its request-level
allocation, \method outperforms fixed configurations, per-setting oracle
selection, and online capacity reallocation.
Its consistent gains across EAGLE-3, DFlash, and integrated MTP demonstrate
that the scheduling benefit generalizes across different proposal mechanisms.

\subsection{Scheduling Dynamics Under Load Variation}
\label{sec:exp_trace}

\begin{figure*}[t!]
    \centering
    \includegraphics[width=1.00\textwidth,keepaspectratio]{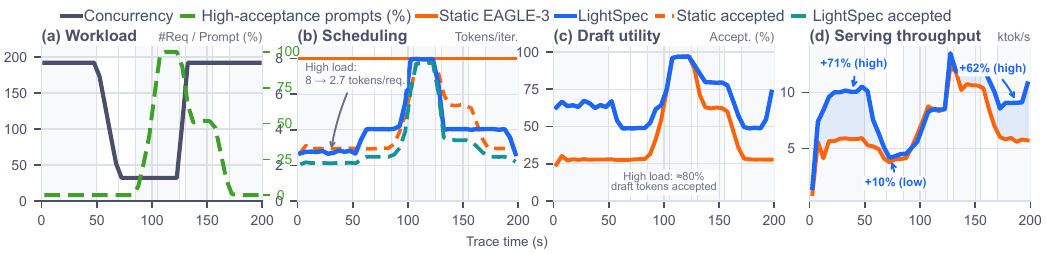}
    \caption{Scheduler response to changing load and prompt predictability.}
    \label{fig:scheduling_dynamics}
\end{figure*}

\mypara{Experiment setting}
We evaluate scheduling dynamics on Qwen3-14B with EAGLE-3 at TP1.
LightSpec and static EAGLE-3 ($K=7$) replay the same 200-second
non-stationary trace, aggregated over 5-second windows.
As shown in Figure~\ref{fig:scheduling_dynamics}(a), concurrency follows
$192\rightarrow32\rightarrow192$, while the high-acceptance prompts ratio rises
from 0\% to 100\% and then falls back to 0\%.

\mypara{Scheduling response}
Under high load and low predictability, LightSpec reduces verification from
eight to about 2.7 tokens per request.
This removes more unproductive Draft and Verify work than accepted progress,
raising the physical draft-token acceptance rate from 28\% to 62\% and
throughput by up to 71\%.

When concurrency falls to 32 and predictability increases, LightSpec expands
verification toward eight tokens and accepts over six tokens per iteration.
After concurrency returns to 192, it contracts verification to about four
tokens despite high predictability, maintaining nearly 80\% physical acceptance.
As predictability later declines, the budget falls further to about 2.6 tokens,
yielding 62\% higher throughput in the final high-load phase.

\mypara{Takeaway}
LightSpec expands speculation when it is useful and affordable, but contracts it
under contention or low acceptance, preserving speculative-decoding gains across
changing serving conditions.

\subsection{Acceptance Efficiency and Throughput}
\label{sec:exp_acceptance}

\begin{table*}[t!]
\centering
\scriptsize
\caption{End-to-end results at concurrency 64.
MAT is mean accepted tokens per step; Spd. is output-token throughput normalized to autoregressive decoding. Qwen3.5 uses its integrated MTP heads with $K=5$.
}
\label{tab:c64-lightspec-results}
\setlength{\tabcolsep}{7pt}
\resizebox{\textwidth}{!}{%
\begin{tabular}{llcccccccccc}
\toprule
\multirow{2}{*}{\textbf{Model}} & \multirow{2}{*}{\textbf{Method}}
& \multicolumn{2}{c}{\textbf{ShareGPT}}
& \multicolumn{2}{c}{\textbf{MMLU}}
& \multicolumn{2}{c}{\textbf{PubMedQA}}
& \multicolumn{2}{c}{\textbf{MT-Bench}}
& \multicolumn{2}{c}{\textbf{AIME25}} \\
\cmidrule(lr){3-4}\cmidrule(lr){5-6}\cmidrule(lr){7-8}\cmidrule(lr){9-10}\cmidrule(lr){11-12}
& & MAT & Spd. & MAT & Spd. & MAT & Spd. & MAT & Spd. & MAT & Spd. \\
\midrule
& EAGLE-3(7) & 2.7049 & 0.9321x & 3.2874 & 1.0871x & 2.7442 & 0.9494x & 2.7074 & 0.9072x & 4.1725 & 1.0062x \\
\rowcolor{Sky!8}
\cellcolor{white} & \textbf{LightSpec} EAGLE-3 & 2.2440 & \textbf{1.1463x} & 2.2277 & \textbf{1.1530x} & 2.0501 & \textbf{1.1238x} & 2.0172 & \textbf{1.0369x} & 3.0071 & \textbf{1.0495x} \\
\cmidrule(lr){2-12}
& DFlash(7) & 2.1043 & 0.8532x & 2.3719 & 0.9157x & 2.1081 & 0.8512x & 2.0444 & 0.8014x & 2.1910 & 0.7131x \\
\rowcolor{Sky!8}
\cellcolor{white}\multirow{-4}{*}{\shortstack{Qwen3\\4B}}
& \textbf{LightSpec} DFlash & 1.9016 & \textbf{0.9904x} & 1.8260 & \textbf{0.9823x} & 1.7200 & \textbf{0.9603x} & 1.7252 & \textbf{0.9261x} & 1.8405 & \textbf{0.7719x} \\
\midrule
& EAGLE-3(7) & 2.9281 & 0.9323x & 3.3501 & 1.0926x & 2.8224 & 0.9291x & 2.8465 & 0.8976x & 4.1803 & 1.5947x \\
\rowcolor{Sky!8}
\cellcolor{white} & \textbf{LightSpec} EAGLE-3 & 2.4529 & \textbf{1.2161x} & 2.2429 & \textbf{1.2296x} & 2.0804 & \textbf{1.1905x} & 2.4307 & \textbf{1.1561x} & 2.3451 & \textbf{1.7827x} \\
\cmidrule(lr){2-12}
& DFlash(7) & 3.4620 & 1.1948x & 3.7945 & 1.2649x & 3.3062 & 1.1695x & 3.3539 & 1.1310x & 5.1009 & \textbf{1.5425x} \\
\rowcolor{Sky!8}
\cellcolor{white}\multirow{-4}{*}{\shortstack{Qwen3\\8B}}
& \textbf{LightSpec} DFlash & 3.2072 & \textbf{1.3243x} & 3.0780 & \textbf{1.4313x} & 2.8775 & \textbf{1.3301x} & 3.0186 & \textbf{1.2878x} & 4.9393 & 1.5362x \\
\midrule
& EAGLE-3(7) & 2.8141 & 0.8945x & 3.4402 & 1.1440x & 2.8588 & 0.9297x & 2.7318 & 0.8499x & 4.3347 & 1.5880x \\
\rowcolor{Sky!8}
\cellcolor{white} & \textbf{LightSpec} EAGLE-3 & 2.3872 & \textbf{1.2292x} & 2.2809 & \textbf{1.2854x} & 2.1037 & \textbf{1.2667x} & 2.3587 & \textbf{1.1879x} & 2.4173 & \textbf{1.8539x} \\
\cmidrule(lr){2-12}
& DFlash(7) & 3.3633 & 1.0932x & 3.9352 & 1.3517x & 3.3092 & 1.1193x & 3.2577 & 1.0489x & 5.1694 & 1.5149x \\
\rowcolor{Sky!8}
\cellcolor{white}\multirow{-4}{*}{\shortstack{Qwen3\\14B}}
& \textbf{LightSpec} DFlash & 3.1952 & \textbf{1.3243x} & 3.0515 & \textbf{1.4337x} & 2.9080 & \textbf{1.3977x} & 2.9504 & \textbf{1.2882x} & 4.9866 & \textbf{1.5744x} \\
\midrule
& Static MTP(5) & 3.6376 & 1.0488x & 4.1319 & 1.1214x & 4.0785 & 1.1839x & 4.0098 & 0.9904x & 4.6728 & 1.3225x \\
\rowcolor{Sky!8}
\cellcolor{white}\multirow{-2}{*}{\shortstack{Qwen3.5\\MTP}}
& \textbf{LightSpec} MTP & 2.5743 & \textbf{1.2354x} & 2.7112 & \textbf{1.2339x} & 2.6872 & \textbf{1.3877x} & 2.6588 & \textbf{1.1244x} & 2.8716 & \textbf{1.3670x} \\
\bottomrule
\end{tabular}%
}
\end{table*}

\begin{figure}[t!]
    \centering
    \includegraphics[width=0.78\textwidth,keepaspectratio]{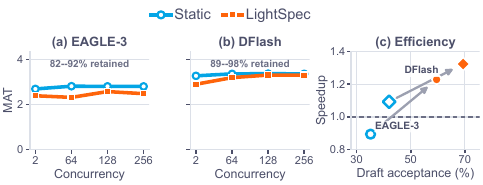}
    \caption{Accepted progress and acceptance efficiency.}
    \label{fig:acceptance-throughput}
\end{figure}
Table~\ref{tab:c64-lightspec-results} gives a controlled snapshot at
concurrency 64 across four target-model configurations and three proposal
mechanisms.
\ifdefined\LightSpecTechnicalReport
The complete report table covers all five workloads, including PubMedQA, and
keeps MAT and speedup in separate columns. Across its 35 matched settings,
\method reports a lower MAT than its static counterpart while improving
autoregressive-normalized throughput in 34 settings. The only regression is
Qwen3-8B with DFlash on AIME25, where speedup changes slightly from
$1.5425\times$ to $1.5362\times$. With integrated MTP, \method improves
throughput by 3--18\% over static MTP even as MAT falls from 3.64--4.67 to
2.57--2.87.
\else
Across all 28 settings in the compact table, \method reports a lower MAT than
its static counterpart. At the displayed precision, it also matches or
improves autoregressive-normalized throughput in every setting: 27 are strict
improvements and one is tied. The pattern is not specific to a separate
drafter. With integrated MTP, \method improves throughput by 3--18\% over
static MTP even as MAT falls from 3.64--4.67 to 2.57--2.87.
\fi

Figure~\ref{fig:acceptance-throughput} explains why lower MAT can coexist with
higher throughput. Panels (a) and (b) fix the maximum proposal depth at 7,
ruling out a gain obtained simply by shortening the configured speculative
segment. Across concurrency, \method retains 82.4--91.8\% of static EAGLE-3
MAT and 88.6--98.2\% of static DFlash MAT, so useful accepted progress
decreases only moderately. Panel (c) then uses the
Table~\ref{tab:c64-lightspec-results} configurations at concurrency 64.
Physical draft-token acceptance rises from 35.2\% to 59.6\% for EAGLE-3 and
from 42.0\% to 69.4\% for DFlash, while autoregressive-normalized throughput
increases from $0.895\times$ to $1.229\times$ and from $1.093\times$ to
$1.324\times$, respectively.

\mypara{Takeaway}
Together, Table~\ref{tab:c64-lightspec-results} and
Figure~\ref{fig:acceptance-throughput} show that maximizing MAT is not the
right objective under serving contention. \method accepts slightly fewer
tokens per verification step, but removes a much larger share of low-value
Draft and Verify work. The resulting increase in useful progress per physical
speculative token outweighs the moderate MAT reduction, making acceptance
efficiency and physical verification workload more predictive of serving
throughput than MAT alone.

\begin{table}[t!]
  \centering
  \caption{Core-component ablation. Throughput is normalized to full
  \method in the corresponding setting.}
  \label{tab:component-ablation}
  \small
  \setlength{\tabcolsep}{3.0pt}
  \begin{tabular}{lccc}
    \toprule
    Component removed & Ablated design & Norm. & Drop \\
    \midrule
    Two-stage budget
      & Coupled depth
      & 0.898
      & $-10.2\%$ \\
    Confidence-guided fill
      & Uniform allocation
      & 0.761
      & $-23.9\%$ \\
    Batch-level estimation
      & No EMA
      & 0.893
      & $-10.7\%$ \\
    Preparation overlap
      & Serial preparation
      & 0.923
      & $-7.7\%$ \\
    \bottomrule
  \end{tabular}
\end{table}

\subsection{Ablation Study}
\label{sec:exp_ablation}
We ablate four components of \method on Qwen3-14B with EAGLE-3
\ifdefined\LightSpecTechnicalReport
($K=7$), and normalize each result to full \method in its corresponding
setting. The two-stage budget and preparation-overlap ablations use ShareGPT at
concurrency 256. Confidence-guided filling is evaluated at concurrency 192 on a
heterogeneous workload that interleaves predictable and ShareGPT requests,
where request-level allocation is most relevant. The EMA row uses a bursty
workload; its normalized result is interpreted within that setting.
\else
($K=7$). All ablations are evaluated under the same model, workload,
concurrency, and runtime configuration, and each result is normalized to full
\method under this shared setting.
\fi

Table~\ref{tab:component-ablation} shows that removing two-stage budgeting,
confidence-guided filling, batch-level EMA smoothing, and preparation overlap
reduces throughput by 10.2\%, 23.9\%, 10.7\%, and 7.7\%, respectively.
Uniform allocation causes the largest loss by assigning verification capacity
to low-value candidates.
\ifdefined\LightSpecTechnicalReport
Each row is compared against the full scheduler under the same row-specific
condition. Together, the results confirm the benefits of separate Draft and
Verify budgets, stable runtime feedback, and hiding scheduling preparation from
the critical path.
\else
Because all four variants are measured under the same setting, their relative
drops directly compare the contribution of each component. The remaining
results confirm the benefits of separate Draft and Verify budgets, stable
runtime feedback, and hiding scheduling preparation from the critical path.
\fi

\subsection{Runtime Cost and Verification Savings}
\label{sec:exp_overhead}

\begin{figure}[t!]
    \centering
    \includegraphics[width=0.72\textwidth,keepaspectratio]{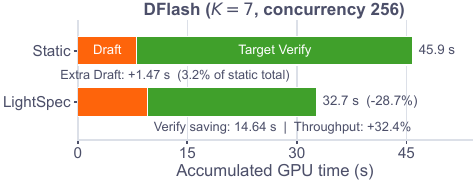}
    \caption{Accumulated Draft and Target-Verify GPU time for Qwen3-14B with
    DFlash on ShareGPT (TP1, concurrency 256, $K=7$). The bars sum the two
    measured GPU phases; they do not represent end-to-end wall-clock latency.}
    \label{fig:runtime-microbenchmarks}
\end{figure}

\mypara{Experimental setting}
We examine where dynamic scheduling spends and saves work using the
Qwen3-14B/ShareGPT DFlash run at concurrency 256, TP1, and $K=7$.
Figure~\ref{fig:runtime-microbenchmarks} reports accumulated GPU time for
candidate generation and target verification, alongside separately measured
request throughput.

\mypara{Cost--benefit breakdown}
The recorded verification-call count increases from 662 to 767, while
accumulated Draft GPU time rises from 8.10\,s to 9.57\,s.
The extra 1.47\,s is 3.2\% of the static run's combined Draft and
Target-Verify GPU time. Meanwhile, the number of physical target-verification
rows falls from 698,256 to 346,912, a 50.3\% reduction.
Target-Verify GPU time consequently falls from 37.80\,s to 23.16\,s.
This 14.64\,s saving is approximately $9.9\times$ the additional Draft cost.
The sum of the two measured phases decreases from 45.89\,s to 32.73\,s
($-28.7\%$), while request throughput increases from 9.40 to
12.45 requests/s ($+32.4\%$).

\mypara{Interpretation and measurement scope}
This breakdown supports the central scheduling tradeoff: a modest increase
in candidate-generation work can be worthwhile when it avoids substantially
more target verification. It measures the net change in model GPU work, not
the isolated CPU planning or GPU selection latency. Accumulated GPU phase
times and end-to-end throughput have different denominators and must not be
treated as reciprocal measures of the same latency. The result is a single
configuration-level diagnostic; it does not establish an overhead bound for
all workloads.

\section{Related Work}
\label{sec:related}

\mypara{Proposal mechanisms}
Speculative decoding uses lightweight proposals and parallel verification to
reduce target-model iterations~\cite{pmlr-v202-leviathan23a,chen2023accelerating}.
Candidate generators include integrated multi-token
heads~\cite{cai2024medusa,pmlr-v235-gloeckle24a}, autoregressive EAGLE-style
drafters~\cite{li2025eagle3scalinginferenceacceleration}, and parallel-block
methods such as DFlash~\cite{chen2026dflashblockdiffusionflash}.
\method is complementary to these proposal designs: it adapts their physical
Draft and Verify workloads through a common runtime interface.

\mypara{Adaptive speculation}
Prior work adapts proposal length based on confidence, acceptance history, or
serving feedback~\cite{mamou2024dynamicspeculationlookaheadaccelerates,huang2025specdecboostingspeculativedecoding,liu2025pearl},
while other methods allocate verification capacity across batched
requests~\cite{wu-etal-2025-tetris,hu2026echoelasticspeculativedecoding}.
Serving-aware approaches further incorporate workload conditions into
speculation
control~\cite{liu2025turbospecclosedloopspeculationcontrol,huang2025specdec,zhang2026learningtodraft}.
These methods optimize individual parts of the scheduling loop. In contrast,
LightSpec separates current Verify sizing, subsequent Draft planning, and
candidate allocation. Batch-level feedback guides the first two, while current
prefix-survival scores fill the selected capacity. This design provides
training-free adaptation across proposal mechanisms without coupling both
workloads to a single configuration.

\mypara{Serving integration}
LLM serving systems rely on iteration-level scheduling, continuous batching,
and paged KV-cache management~\cite{orca,vllm,gong2025pastfuture}.
\method keeps coarse-grained workload selection off the critical path through
one-step-ahead preparation and performs only GPU-side candidate binding after the current Draft outputs become available.

\section{Conclusion}
LightSpec shows that runtime-aware allocation sustains dynamic speculative
decoding across diverse workloads, improving request throughput by up to 69\%
over static baselines and 16.8\% over ECHO. By separating verification sizing,
draft planning, and candidate allocation, it adapts efficiently to changing
acceptance behavior and serving conditions. Its one-step-ahead execution
converts dynamic scheduling decisions into practical end-to-end GPU-time
savings. Future work will extend it to multi-GPU, disaggregated, and SLO-aware
serving environments.

\clearpage
\bibliographystyle{plainnat}
\bibliography{technical_report/kdd2026_conference}

@InProceedings{pmlr-v202-leviathan23a,
  title = 	 {Fast Inference from Transformers via Speculative Decoding},
  author =       {Leviathan, Yaniv and Kalman, Matan and Matias, Yossi},
  booktitle = 	 {Proceedings of the 40th International Conference on Machine Learning},
  pages = 	 {19274--19286},
  year = 	 {2023},
  editor = 	 {Krause, Andreas and Brunskill, Emma and Cho, Kyunghyun and Engelhardt, Barbara and Sabato, Sivan and Scarlett, Jonathan},
  volume = 	 {202},
  series = 	 {Proceedings of Machine Learning Research},
  month = 	 {23--29 Jul},
  publisher =    {PMLR},
  url = 	 {https://proceedings.mlr.press/v202/leviathan23a.html}
}

@misc{mamou2024dynamicspeculationlookaheadaccelerates,
      title={Dynamic Speculation Lookahead Accelerates Speculative Decoding of Large Language Models}, 
      author={Jonathan Mamou and Oren Pereg and Daniel Korat and Moshe Berchansky and Nadav Timor and Moshe Wasserblat and Roy Schwartz},
      year={2024},
      eprint={2405.04304},
      archivePrefix={arXiv},
      primaryClass={cs.CL},
      url={https://arxiv.org/abs/2405.04304}, 
}

@article{chen2023accelerating,
  title         = {Accelerating Large Language Model Decoding with Speculative Sampling},
  author        = {Chen, Charlie and Borgeaud, Sebastian and Irving, Geoffrey and Lespiau, Jean-Baptiste and Sifre, Laurent and Jumper, John},
  journal       = {arXiv preprint arXiv:2302.01318},
  year          = {2023},
  eprint        = {2302.01318},
  archivePrefix = {arXiv},
  primaryClass  = {cs.CL},
  url           = {https://arxiv.org/abs/2302.01318}
}

@inproceedings{cai2024medusa,
  title     = {{Medusa}: Simple {LLM} Inference Acceleration Framework with Multiple Decoding Heads},
  author    = {Cai, Tianle and Li, Yuhong and Geng, Zhengyang and Peng, Hongwu and Lee, Jason D. and Chen, Deming and Dao, Tri},
  booktitle = {Proceedings of the 41st International Conference on Machine Learning},
  series    = {Proceedings of Machine Learning Research},
  volume    = {235},
  pages     = {5209--5235},
  publisher = {PMLR},
  year      = {2024},
  url       = {https://proceedings.mlr.press/v235/cai24b.html}
}

@InProceedings{pmlr-v235-gloeckle24a,
  title = 	 {Better \& Faster Large Language Models via Multi-token Prediction},
  author =       {Gloeckle, Fabian and Youbi Idrissi, Badr and Roziere, Baptiste and Lopez-Paz, David and Synnaeve, Gabriel},
  booktitle = 	 {Proceedings of the 41st International Conference on Machine Learning},
  pages = 	 {15706--15734},
  year = 	 {2024},
  editor = 	 {Salakhutdinov, Ruslan and Kolter, Zico and Heller, Katherine and Weller, Adrian and Oliver, Nuria and Scarlett, Jonathan and Berkenkamp, Felix},
  volume = 	 {235},
  series = 	 {Proceedings of Machine Learning Research},
  month = 	 {21--27 Jul},
  publisher =    {PMLR},
  url = 	 {https://proceedings.mlr.press/v235/gloeckle24a.html}
}

@misc{li2025eagle3scalinginferenceacceleration,
      title={EAGLE-3: Scaling up Inference Acceleration of Large Language Models via Training-Time Test}, 
      author={Yuhui Li and Fangyun Wei and Chao Zhang and Hongyang Zhang},
      year={2025},
      eprint={2503.01840},
      archivePrefix={arXiv},
      primaryClass={cs.CL},
      url={https://arxiv.org/abs/2503.01840}, 
}

@misc{chen2026dflashblockdiffusionflash,
      title={DFlash: Block Diffusion for Flash Speculative Decoding}, 
      author={Jian Chen and Yesheng Liang and Zhijian Liu},
      year={2026},
      eprint={2602.06036},
      archivePrefix={arXiv},
      primaryClass={cs.CL},
      url={https://arxiv.org/abs/2602.06036}, 
}

@misc{huang2025specdecboostingspeculativedecoding,
      title={SpecDec++: Boosting Speculative Decoding via Adaptive Candidate Lengths}, 
      author={Kaixuan Huang and Xudong Guo and Mengdi Wang},
      year={2025},
      eprint={2405.19715},
      archivePrefix={arXiv},
      primaryClass={cs.CL},
      url={https://arxiv.org/abs/2405.19715}, 
}

@misc{liu2025turbospecclosedloopspeculationcontrol,
      title={TurboSpec: Closed-loop Speculation Control System for Optimizing LLM Serving Goodput}, 
      author={Xiaoxuan Liu and Jongseok Park and Langxiang Hu and Woosuk Kwon and Zhuohan Li and Chen Zhang and Kuntai Du and Xiangxi Mo and Kaichao You and Alvin Cheung and Zhijie Deng and Ion Stoica and Hao Zhang},
      year={2025},
      eprint={2406.14066},
      archivePrefix={arXiv},
      primaryClass={cs.AI},
      url={https://arxiv.org/abs/2406.14066}, 
}

@inproceedings{huang2025specdec,
author = {Huang, Kaiyu and Wu, Hao and Shi, Zhubo and Zou, Han and Yu, Minchen and Shi, Qingjiang},
title = {AdaSpec: Adaptive Speculative Decoding for Fast, SLO-Aware Large Language Model Serving},
year = {2026},
isbn = {9798400722769},
publisher = {Association for Computing Machinery},
address = {New York, NY, USA},
url = {https://doi.org/10.1145/3772052.3772239},
doi = {10.1145/3772052.3772239},
booktitle = {Proceedings of the 2025 ACM Symposium on Cloud Computing},
pages = {361–374},
numpages = {14},
location = {
},
series = {SoCC '25}
}

@inproceedings{wu-etal-2025-tetris,
    title = "{TETRIS}: Optimal Draft Token Selection for Batch Speculative Decoding",
    author = "Wu, Zhaoxuan  and
      Zhou, Zijian  and
      Verma, Arun  and
      Prakash, Alok  and
      Rus, Daniela  and
      Low, Bryan Kian Hsiang",
    editor = "Che, Wanxiang  and
      Nabende, Joyce  and
      Shutova, Ekaterina  and
      Pilehvar, Mohammad Taher",
    booktitle = "Proceedings of the 63rd Annual Meeting of the Association for Computational Linguistics (Volume 1: Long Papers)",
    month = jul,
    year = "2025",
    address = "Vienna, Austria",
    publisher = "Association for Computational Linguistics",
    url = "https://aclanthology.org/2025.acl-long.1598/",
    doi = "10.18653/v1/2025.acl-long.1598",
    pages = "33329--33345",
    ISBN = "979-8-89176-251-0"
}

@misc{hu2026echoelasticspeculativedecoding,
      title={ECHO: Elastic Speculative Decoding with Sparse Gating for High-Concurrency Scenarios}, 
      author={Xinyi Hu and Yuhao Shen and Baolin Zhang and Hengxin Zhang and Jun Dai and Shuang Ge and Lei Chen and Yue Li and Mingcheng Wan},
      year={2026},
      eprint={2604.09603},
      archivePrefix={arXiv},
      primaryClass={cs.DC},
      url={https://arxiv.org/abs/2604.09603}, 
}

@inproceedings{
liu2025pearl,
title={{PEARL}: Parallel Speculative Decoding with Adaptive Draft Length},
author={Tianyu Liu and Yun Li and Qitan Lv and Kai Liu and Jianchen Zhu and Winston Hu and Xiao Sun},
booktitle={The Thirteenth International Conference on Learning Representations},
year={2025},
url={https://openreview.net/forum?id=QOXrVMiHGK}
}

@inproceedings{orca,
  author    = {Gyeong-In Yu and Joo Seong Jeong and Geon-Woo Kim and
               Soojeong Kim and Byung-Gon Chun},
  title     = {Orca: A Distributed Serving System for Transformer-Based
               Generative Models},
  booktitle = {16th USENIX Symposium on Operating Systems Design and
               Implementation (OSDI 22)},
  year      = {2022},
  pages     = {521--538},
  publisher = {USENIX Association}
}

@inproceedings{vllm,
  author    = {Woosuk Kwon and Zhuohan Li and Siyuan Zhuang and Ying Sheng and
               Lianmin Zheng and Cody Hao Yu and Joseph E. Gonzalez and
               Hao Zhang and Ion Stoica},
  title     = {Efficient Memory Management for Large Language Model Serving
               with PagedAttention},
  booktitle = {Proceedings of the 29th Symposium on Operating Systems
               Principles (SOSP)},
  year      = {2023},
  pages     = {611--626},
  doi       = {10.1145/3600006.3613165}
}

@misc{gong2025pastfuture,
  title         = {Past-Future Scheduler for LLM Serving under SLA Guarantees},
  author        = {Ruihao Gong and Shihao Bai and Siyu Wu and Yunqian Fan
                   and Zaijun Wang and Xiuhong Li and Hailong Yang
                   and Xianglong Liu},
  year          = {2025},
  eprint        = {2507.10150},
  archivePrefix = {arXiv},
  primaryClass  = {cs.DC},
  url           = {https://arxiv.org/abs/2507.10150}
}

@misc{hu2026smartthinkerprogressivechainofthoughtlength,
      title={SmartThinker: Progressive Chain-of-Thought Length Calibration for Efficient Large Language Model Reasoning}, 
      author={Chenzhi Hu and Qinzhe Hu and Yuhang Xu and Junyi Chen and Ruijie Wang and Shengzhong Liu and Jianxin Li and Fan Wu and Guihai Chen},
      year={2026},
      eprint={2603.08000},
      archivePrefix={arXiv},
      primaryClass={cs.CL},
      url={https://arxiv.org/abs/2603.08000}, 
}

@misc{chen2026faser,
      title={{FASER}: Fine-Grained Phase Management for Speculative Decoding in Dynamic {LLM} Serving},
      author={Wenyan Chen and Chengzhi Lu and Yanying Lin and Dmitrii Ustiugov},
      year={2026},
      eprint={2604.20503},
      archivePrefix={arXiv},
      primaryClass={cs.DC},
      url={https://arxiv.org/abs/2604.20503},
}

@article{xu2026bubblespec,
  title={BubbleSpec: Turning Long-Tail Bubbles into Speculative Rollout Drafts for Synchronous Reinforcement Learning},
  author={Xu, Yuhang and Tian, Kaibin and Tian, Yang and Yang, Zhice and Yu, Yifeng and Li, Yan and Liu, Shengzhong and Wu, Fan and Chen, Guihai},
  journal={arXiv preprint arXiv:2605.08862},
  year={2026}
}

@article{guo2025deepseek,
  title={Deepseek-r1: Incentivizing reasoning capability in llms via reinforcement learning},
  author={Guo, Daya and Yang, Dejian and Zhang, Haowei and Song, Junxiao and Wang, Peiyi and Zhu, Qihao and Xu, Runxin and Zhang, Ruoyu and Ma, Shirong and Bi, Xiao and others},
  journal={arXiv preprint arXiv:2501.12948},
  year={2025}
}

@inproceedings{yao2022react,
  title={React: Synergizing reasoning and acting in language models},
  author={Yao, Shunyu and Zhao, Jeffrey and Yu, Dian and Shafran, Izhak and Narasimhan, Karthik R and Cao, Yuan},
  booktitle={NeurIPS 2022 Foundation Models for Decision Making Workshop},
  year={2022}
}

@inproceedings{chen2025pre3,
  title={Pre3: Enabling deterministic pushdown automata for faster structured LLM generation},
  author={Chen, Junyi and Bai, Shihao and Wang, Zaijun and Wu, Siyu and Du, Chuheng and Yang, Hailong and Gong, Ruihao and Liu, Shengzhong and Wu, Fan and Chen, Guihai},
  booktitle={Proceedings of the 63rd Annual Meeting of the Association for Computational Linguistics (Volume 1: Long Papers)},
  pages={11253--11267},
  year={2025}
}

@inproceedings{chen2026tokenflow,
  title={TokenFlow: Responsive LLM Text Streaming Serving under Request Burst via Preemptive Scheduling},
  author={Chen, Junyi and Du, Chuheng and Liu, Renyuan and Yao, Shuochao and Yan, Dingtian and Liao, Jiang and Liu, Shengzhong and Wu, Fan and Chen, Guihai},
  booktitle={Proceedings of the 21st European Conference on Computer Systems},
  pages={497--513},
  year={2026}
}

@article{du2026c,
  title={$C^2$ KV: Compressed and Composable KV Cache Reuse for Efficient LLM Inference},
  author={Du, Chuheng and Chen, Junyi and Tang, Hanlin and Liu, Kan and Lan, Tao and Qu, Lin and Niu, Chaoyue and Liu, Shengzhong and Chen, Guihai and Wu, Fan},
  journal={arXiv preprint arXiv:2607.17715},
  year={2026}
}

@article{yang2025qwen3,
  title={Qwen3 technical report},
  author={Yang, An and Li, Anfeng and Yang, Baosong and Zhang, Beichen and Hui, Binyuan and Zheng, Bo and Yu, Bowen and Gao, Chang and Huang, Chengen and Lv, Chenxu and others},
  journal={arXiv preprint arXiv:2505.09388},
  year={2025}
}

@misc{qwen3.5,
    title  = {{Qwen3.5}: Towards Native Multimodal Agents},
    author = {{Qwen Team}},
    month  = {February},
    year   = {2026},
    url    = {https://qwen.ai/blog?id=qwen3.5}
}

@misc{mimoultraspeed,
    title  = {MiMo-V2.5-Pro-UltraSpeed: Pushing 1T-Parameter Model Generation Speed to 1000 TPS},
    author = {{Xiaomi MiMo}},
    month  = {June},
    year   = {2026},
    url    = {https://mimo.xiaomi.com/blog/mimo-tilert-1000tps}
}

@misc{sharegpt2023,
      author={{ShareGPT}},
      title={{ShareGPT}: Share Your Wildest Conversations with {ChatGPT}},
      year={2023},
      howpublished={\url{https://sharegpt.com/}},
}

@inproceedings{zheng2023judging,
      title={Judging {LLM}-as-a-Judge with {MT-Bench} and Chatbot Arena},
      author={Lianmin Zheng and Wei-Lin Chiang and Ying Sheng and Siyuan Zhuang and Zhanghao Wu and Yonghao Zhuang and Zi Lin and Zhuohan Li and Dacheng Li and Eric P. Xing and Hao Zhang and Joseph E. Gonzalez and Ion Stoica},
      booktitle={Advances in Neural Information Processing Systems Datasets and Benchmarks Track},
      year={2023},
      url={https://arxiv.org/abs/2306.05685},
}

@inproceedings{hendrycks2021measuring,
      title={Measuring Massive Multitask Language Understanding},
      author={Dan Hendrycks and Collin Burns and Steven Basart and Andy Zou and Mantas Mazeika and Dawn Song and Jacob Steinhardt},
      booktitle={International Conference on Learning Representations},
      year={2021},
      url={https://openreview.net/forum?id=d7KBjmI3GmQ},
}

@inproceedings{jin-etal-2019-pubmedqa,
      title={{P}ub{M}ed{QA}: A Dataset for Biomedical Research Question Answering},
      author={Qiao Jin and Bhuwan Dhingra and Zhengping Liu and William Cohen and Xinghua Lu},
      booktitle={Proceedings of the 2019 Conference on Empirical Methods in Natural Language Processing and the 9th International Joint Conference on Natural Language Processing},
      pages={2567--2577},
      year={2019},
      publisher={Association for Computational Linguistics},
      doi={10.18653/v1/D19-1259},
      url={https://aclanthology.org/D19-1259/},
}

@misc{zhang2026learningtodraft,
      title={Learning to Draft: Adaptive Speculative Decoding with Reinforcement Learning},
      author={Jiebin Zhang and Zhenghan Yu and Liang Wang and Nan Yang and Eugene J. Yu and Zheng Li and Yifan Song and Dawei Zhu and Xingxing Zhang and Furu Wei and Sujian Li},
      year={2026},
      eprint={2603.01639},
      archivePrefix={arXiv},
      primaryClass={cs.CL},
      url={https://arxiv.org/abs/2603.01639},
}

@inproceedings{chen2026vistar,
  title={Vistar: Enhancing the Perception Capability of LLMs under Imprecise IMU-Text Alignment},
  author={Chen, Yatong and Hu, Chenzhi and He, Bowen and Wang, Ruijie and Ouyang, Xiaomin and Liu, Shengzhong and Li, Jianxin and Wu, Fan and Chen, Guihai},
  booktitle={Proceedings of the 32nd ACM SIGKDD Conference on Knowledge Discovery and Data Mining V. 1},
  pages={128--139},
  year={2026}
}

@article{jaech2024openai,
  title={Openai o1 system card},
  author={Jaech, Aaron and Kalai, Adam and Lerer, Adam and Richardson, Adam and El-Kishky, Ahmed and Low, Aiden and Helyar, Alec and Madry, Aleksander and Beutel, Alex and Carney, Alex and others},
  journal={arXiv preprint arXiv:2412.16720},
  year={2024}
}

@article{zeng2026glm,
  title={Glm-5: from vibe coding to agentic engineering},
  author={Zeng, Aohan and Lv, Xin and Hou, Zhenyu and Du, Zhengxiao and Zheng, Qinkai and Chen, Bin and Yin, Da and Ge, Chendi and Huang, Chenghua and Xie, Chengxing and others},
  journal={arXiv preprint arXiv:2602.15763},
  year={2026}
}

@article{xu2026deepseek,
  title={Deepseek-v4: Towards highly efficient million-token context intelligence},
  author={Xu, Anyi and Lin, Bangcai and Xue, Bing and Wang, Bingxuan and Xu, Bingzheng and Wu, Bochao and Zhang, Bowei and Lin, Chaofan and Dong, Chen and Ling, Chenchen and others},
  journal={arXiv preprint arXiv:2606.19348},
  year={2026}
}

@article{zheng2024sglang,
  title={Sglang: Efficient execution of structured language model programs},
  author={Zheng, Lianmin and Yin, Liangsheng and Xie, Zhiqiang and Sun, Chuyue and Huang, Jeff and Yu, Cody H and Cao, Shiyi and Kozyrakis, Christos and Stoica, Ion and Gonzalez, Joseph E and others},
  journal={Advances in neural information processing systems},
  volume={37},
  pages={62557--62583},
  year={2024}
}

\clearpage
\appendix
\section{Variance Reduction from Batch Aggregation and EMA}
\label{app:batch_progress_variance}

We analyze the variance reduction provided by batch aggregation and temporal
EMA smoothing.
Conditioned on a fixed runtime configuration
$\kappa=(N,B,d)$, let $X_{i,t}\in[0,d_{\max}]$ denote the number of accepted
speculative tokens from request $i$ at iteration $t$.
The normalized batch observation is
\begin{equation}
\widetilde{\rho}_t
=
\frac{N+\sum_{i=1}^{N}X_{i,t}}{B}.
\label{eq:app_batch_observation}
\end{equation}

Assuming conditionally independent request outcomes, Popoviciu's inequality
gives
$\operatorname{Var}(X_{i,t}\mid\kappa)\le d_{\max}^{2}/4$.
Since $N$ and $B$ are fixed under $\kappa$,
\begin{equation}
\operatorname{Var}
\left(
    \widetilde{\rho}_t\mid\kappa
\right)
=
\frac{1}{B^2}
\sum_{i=1}^{N}
\operatorname{Var}(X_{i,t}\mid\kappa)
\le
\frac{N d_{\max}^{2}}{4B^{2}}
\le
\frac{d_{\max}^{2}}{4N},
\label{eq:app_batch_variance}
\end{equation}
where the last inequality follows from $B\geq N$.
Thus, the variance of the workload-level observation decreases with serving
concurrency even when individual request outcomes remain highly variable.

\method applies EMA to the batch observations:
\begin{equation}
\widehat{\rho}_t
=
\beta\widehat{\rho}_{t-1}
+
(1-\beta)\widetilde{\rho}_t.
\label{eq:app_ema}
\end{equation}
Under local stationarity and temporally uncorrelated observation noise, let
$\sigma_{\rho}^{2}
=
\operatorname{Var}(\widetilde{\rho}_t\mid\kappa)$.
The variance after $t$ updates is
\begin{equation}
\operatorname{Var}(\widehat{\rho}_t\mid\kappa)
=
\beta^{2t}\operatorname{Var}(\widehat{\rho}_0\mid\kappa)
+
(1-\beta)^2
\sum_{r=0}^{t-1}\beta^{2r}\sigma_{\rho}^{2}.
\label{eq:app_ema_finite_variance}
\end{equation}
As $t\rightarrow\infty$, the initialization term vanishes and
\begin{equation}
\operatorname{Var}(\widehat{\rho}_t\mid\kappa)
=
\frac{1-\beta}{1+\beta}
\sigma_{\rho}^{2}
\le
\frac{1-\beta}{1+\beta}
\frac{N d_{\max}^{2}}{4B^{2}}.
\label{eq:app_ema_variance}
\end{equation}

Therefore, batch aggregation first reduces the variance across concurrent
requests, while EMA further reduces the remaining temporal variation by the
factor $(1-\beta)/(1+\beta)$.
This two-level variance reduction explains why a lightweight EMA can reliably
track batch-level workload value without predicting request-level accepted
lengths.

\clearpage
\section{Estimation and Scheduling Details}
\label{app:implementation}

This appendix complements the budget-then-fill framework with the choices
needed to instantiate its online estimator: what is averaged, how observations
are grouped, how the scheduler starts without feedback, and how it evaluates
configurations that have not yet been executed. These choices retain the
objective of minimizing execution time per committed token.

\subsection{EMA Estimation and Feedback Granularity}

Let $\ell_i$ be the number of tokens committed for request $i$ after a
verification pass, including its mandatory target token. An eligible batch
provides one normalized progress observation,
\begin{equation}
  \rho_t=\frac{U_t}{B_t},
  \qquad U_t=\sum_{i=1}^{N_t}\ell_i.
  \label{eq:impl_progress_sample}
\end{equation}
Thus, $\rho_t$ measures useful progress per physical verification row, rather
than the fraction of draft tokens accepted. It accounts for both the mandatory
progress and the benefit of speculation.

For a configuration $\kappa=(N,B,d)$, the estimate is updated only when that
configuration supplies a new observation:
\begin{equation}
  R_\kappa \leftarrow
  \begin{cases}
    \rho_t, & \text{first observation of }\kappa,\\
    \beta R_\kappa+(1-\beta)\rho_t, & \text{otherwise},
  \end{cases}
  \qquad \beta=0.9.
  \label{eq:impl_ema}
\end{equation}
The first sample initializes the estimate directly; it is not blended with an
arbitrary zero prior. Each subsequent batch contributes weight $0.1$.
Importantly, there is one update per batch, not one per request. Otherwise,
increasing concurrency would also change the estimator's effective smoothing.
An unvisited configuration retains its previous estimate: the decay is indexed
by observations of that configuration, not by elapsed decode iterations.

Feedback must also describe a comparable candidate pool. A newly admitted
request has no preceding proposal and contributes only its mandatory row.
We therefore skip the progress update for a mixed batch containing such
requests, rather than interpret their structural one-token outcomes as poor
draft quality. Their mandatory rows are still executed normally.

\subsection{Configuration Buckets and Cost Initialization}

\mypara{Progress buckets}
The progress table uses the exact tuple $(N,B,d)$ as its key: two observations
share an EMA only if their request count, physical verification budget, and
available proposal depth all match. Here, $d$ is the depth that produced the
candidates being verified, not the depth selected for the next proposal.
Keeping $d$ in the key matters because a larger candidate pool can improve
the candidates chosen by Fill even when $N$ and $B$ stay fixed.
For example, $(64,128,3)$ and $(64,128,7)$ have the same average verification
width but remain separate feedback buckets. The estimator does not merge
different concurrency levels merely because they have the same ratio $B/N$.

\mypara{Execution-shape buckets}
Cost lookup uses a different grouping. Before online scheduling, replay
measurements initialize the target and draft execution-cost tables at the
captured physical row counts. Let $\mathcal G$ be the measured target sizes.
For a feasible interval $[a,b]$, the candidate budgets are
\begin{equation}
  \mathcal B(a,b)=\bigl(\mathcal G\cap[a,b]\bigr)\cup\{a,b\}.
  \label{eq:impl_budget_grid}
\end{equation}
The endpoints preserve mandatory progress and the full available proposal,
even if neither coincides with a measured shape. An intermediate, unmeasured
size uses the cost of the next larger measured size; a size above the largest
measurement uses linear scaling from that measurement. This quantization
affects cost prediction only: a progress observation is still assigned to its
actual $(N,B,d)$, not to a rounded graph size.

The draft cost includes all proposal-related forwards. For recurrent
attention-based drafting, this includes extending draft state with verified
rows as well as subsequent draft steps; for block drafting, it includes the
context extension and the block forward. These costs are combined with the
target cost in the objective from the main text. The tables are initialized
from replay measurements, whereas progress is updated online. Consequently,
the cost model is a runtime proxy, not a measurement of complete service
latency; substantial changes in context length or execution conditions can
require renewed profiling.

\subsection{Cold Start and Unseen Configurations}

\mypara{Initial decisions}
Initially, all progress buckets and prefix-survival estimates are empty.
Until an eligible progress observation is available, the scheduler verifies
the full candidate pool that actually exists and requests the maximum
supported draft depth. This obtains feedback without treating missing
statistics as evidence that speculation is ineffective. If only
$N_{\mathrm{old}}$ of the $N$ requests have preceding proposals of depth
$d^{-}$, the current budget is bounded by
\begin{equation}
  N\le B\le B_{\max}
  =\min\!\left(B_{\mathrm{original}},N+N_{\mathrm{old}}d^{-}\right).
  \label{eq:impl_available_rows}
\end{equation}
Cold start therefore never creates verification rows for nonexistent
candidates.

\mypara{Shared prefix-survival estimates}
Exact buckets can be sparse when concurrency changes. To evaluate an unseen
$(N,B,d)$, the scheduler shares a depth-wise estimate across configurations.
A full-width batch, $B=N(d+1)$, provides the observation
\begin{equation}
  a_{j,t}=\frac{1}{N}\sum_{i=1}^{N}\mathbf 1[\ell_i>j],
  \qquad j=1,\ldots,d.
  \label{eq:impl_survival_sample}
\end{equation}
This is the fraction of requests accepting at least the first $j$ draft
tokens. Each depth estimate $A_j$ uses the same first-sample initialization
and EMA decay as Equation~\ref{eq:impl_ema}. Only full-width, eligible
batches update these estimates. In a compressed batch, a deep candidate may
never have been verified; treating its absence as rejection would
systematically depress the estimated value of deeper speculation.

For an unseen configuration, the fallback notionally assigns the $B-N$
draft rows from shallow to deep. Define
\begin{equation}
  q_j=\min\!\left\{N,\max\!\left(0,B-N-(j-1)N\right)\right\},
  \qquad
  \widehat U_{\mathrm{prefix}}=N+\sum_{j=1}^{d}q_j A_j.
  \label{eq:impl_prefix_fallback}
\end{equation}
An unobserved $A_j$ is provisionally set to one. If all depths are unobserved,
this gives $\widehat U_{\mathrm{prefix}}=B$. This optimistic initialization is
a scheduling prior, not an acceptance guarantee. The fallback is also not a
prediction of the exact candidate set selected by GPU Fill: it is a
low-cost estimate for configurations with no direct observations.
Once a configuration has feedback, $B R_\kappa$ takes precedence.
Predicted progress is restricted to the feasible range
$N\le\widehat U\le\min\{B,N(d+1)\}$.

\subsection{Scheduling Procedure and Boundary Conditions}

Algorithm~\ref{alg:report_scheduler} summarizes one logical iteration.
The current verification budget is constrained by the existing proposal.
The next draft depth is evaluated with the widths that it could supply in a
subsequent iteration, using the current request count as a workload proxy.
This distinction allows drafting to become deeper again after a period of
short proposals. The supported depth set $\mathcal D$ is proposer-dependent:
non-attention MTP permits zero draft steps, recurrent attention-based
drafters retain at least one step, and a fixed-block drafter retains its
checkpoint-defined proposal shape.

After budgeting, Fill uses prefix-survival scores to allocate the remaining
$B-N$ rows while retaining every mandatory row. Target verification, rather
than those scores, determines committed progress. The pseudocode describes
these logical dependencies, not a serialization requirement for CPU planning
and GPU execution. Practical execution still requires synchronization for
verification feedback and state updates; the budget-then-fill decomposition
does not remove all such boundaries.

\begin{algorithm}[H]
\caption{LightSpec Scheduling with Online Progress Feedback}
\label{alg:report_scheduler}
\small
\DontPrintSemicolon
\SetAlgoNoEnd
\KwIn{$N$ requests; existing candidates of depth $d^{-}$; $N_{\mathrm{old}}$
requests with proposals; original row count $B_{\mathrm{original}}$;
supported next depths $\mathcal D$}
\KwData{Cost tables; progress EMAs $R$; depth-survival EMAs $A$;
decay $\beta=0.9$}
\KwOut{Committed tokens and a proposal of depth $d^{+}$ for the next iteration}
\BlankLine
\tcp{Missing EMA entries are initialized by their first sample.}
Define $\operatorname{Observe}(x,v)$: initialize $x\leftarrow v$ if missing;
otherwise $x\leftarrow\beta x+(1-\beta)v$\;
Define $\widehat U(N,b,d)$ from $bR_{(N,b,d)}$ if observed, or
Equation~\ref{eq:impl_prefix_fallback} otherwise, clipped to feasible progress\;
Define $J(N,b,d)=[\widehat T_{\mathrm{target}}(b)+
\widehat T_{\mathrm{draft}}(N,b,d)]/\widehat U(N,b,d)$\;
\BlankLine
\tcp{Budget: current candidates and future draft capacity are distinct.}
$B_{\max}\leftarrow\min(B_{\mathrm{original}},N+N_{\mathrm{old}}d^{-})$\;
\eIf{$R$ has no observations}{
  $B\leftarrow B_{\max}$; $d^{+}\leftarrow\max\mathcal D$\;
}{
  $B\leftarrow\arg\min_{b\in\mathcal B(N,B_{\max})}J(N,b,d^{-})$\;
  $d^{+}\leftarrow\arg\min_{d\in\mathcal D}
  \left[\min_{b\in\mathcal B(N,N(d+1))}J(N,b,d)\right]$\;
}
\BlankLine
\tcp{Fill and execute: scores allocate rows; the target decides acceptance.}
Retain one mandatory row per request\;
Select $B-N$ available draft rows by prefix-survival score, preserving prefixes\;
Compact the selected rows and run target verification\;
Commit the verified tokens; obtain lengths $\ell_1,\ldots,\ell_N$\;
Generate the next proposal of depth $d^{+}$ from the committed state\;
\BlankLine
\tcp{Feedback: update once per eligible batch, under the executed depth.}
\If{$N_{\mathrm{old}}=N$}{
  $\rho\leftarrow\left(\sum_{i=1}^{N}\ell_i\right)/B$\;
  $\operatorname{Observe}(R_{(N,B,d^{-})},\rho)$\;
  \If{$B=N(d^{-}+1)$}{
    \For{$j=1,\ldots,d^{-}$}{
      $a_j\leftarrow N^{-1}\sum_{i=1}^{N}\mathbf 1[\ell_i>j]$\;
      $\operatorname{Observe}(A_j,a_j)$\;
    }
  }
}
\end{algorithm}

\end{document}